\documentclass[aps,pra,reprint,amsmath,amssymb,nofootinbib,superscriptaddress]{revtex4-2}

\usepackage[T1]{fontenc}
\usepackage{lmodern}
\usepackage{microtype}
\usepackage{mathtools}
\usepackage{bm}
\usepackage{braket}
\usepackage{xcolor}
\usepackage[normalem]{ulem}
\usepackage{cancel} 
\usepackage{amsthm}
\usepackage{graphicx}
\usepackage{hyperref}
\usepackage{algorithm}
\usepackage{algpseudocode}

\hypersetup{
  colorlinks=true,
  citecolor=blue,
  linkcolor=blue,
  urlcolor=blue
}

\newcommand{\cB}{\mathcal{B}}

\newcommand{\cD}{\mathcal{D}}
\newcommand{\cF}{\mathcal{F}}

\newcommand{\cL}{\mathcal{L}}

\newcommand{\cP}{\mathcal{P}}

\newcommand{\cH}{\mathcal{H}}
\newcommand{\cX}{\mathcal{X}}
\newcommand{\cG}{\mathcal{G}}
\newcommand{\1}{\mathbb{I}}
\newcommand{\E}{\mathbb{E}}
\newcommand{\Prob}{\mathbb{P}}
\newcommand{\Tr}{\operatorname{Tr}}

\newcommand{\sgn}{\operatorname{sgn}}
\newcommand{\supp}{\operatorname{supp}}

\newcommand{\eps}{\varepsilon}
\newcommand{\norm}[1]{\left\lVert #1\right\rVert}
\newcommand{\abs}[1]{\left\lvert #1\right\rvert}
\newcommand{\ketbra}[2]{\lvert #1\rangle\!\langle #2\rvert}
\newcommand{\Ptimes}{\cP_n^{\times}}

\newtheorem{theorem}{Theorem}
\newtheorem{proposition}[theorem]{Proposition}
\newtheorem{lemma}[theorem]{Lemma}
\newtheorem{corollary}[theorem]{Corollary}

\newtheorem{remark}[theorem]{Remark}

\newcommand{\new}[1]{{\color{red!75!black}#1}}  

\begin{document}

\title{Frame-based simulation of Lindblad dynamics via continuous-time Markov chains}

\author{Sam Slezak}
\email{samuel.slezak@ens-lyon.fr}
\affiliation{Inria, ENS Lyon, UCBL, LIP, F-69342 Lyon Cedex 07, France}

\author{Omar Fawzi}
\email{omar.fawzi@inria.fr}
\affiliation{Inria, ENS Lyon, UCBL, LIP, F-69342 Lyon Cedex 07, France}

\author{Tony Jin}
\email{tony.jin@univ-cotedazur.fr}
\affiliation{Universit\'e C\^ote d'Azur, CNRS, Centrale Med, Institut de Physique de Nice, 06200 Nice, France}

\author{Daniel Stilck Fran\c{c}a}
\email{dsfranca@math.ku.dk}
\affiliation{Department of Mathematical Sciences, University of Copenhagen, Denmark}

\author{Mischa Woods}
\email{mischa.woods@inria.fr }
\affiliation{Inria, ENS Lyon, UCBL, LIP, F-69342 Lyon Cedex 07, France}

\begin{abstract}
Classical Monte Carlo simulation of quantum dynamics is limited by a sign problem whose severity depends on the chosen representation. Frame theory has recently appeared as a promising direction to unify a broad class of classical simulation strategies for noisy quantum circuits into a single quasiprobability Monte Carlo scheme. We extend this formalism to continuous time and show that the relevant quantity for computability is a frame- and gauge-dependent bound on the growth of stochastic trajectory weights.
We then introduce a new frame, which we call the Pauli parity frame, and derive within it
 a necessary and sufficient criterion for this growth rate to vanish.
In particular, for unital local noise, this implies that there is a threshold value for the noise above which Pauli sparse observable estimation through classical Monte Carlo sampling is efficient by Gillespie's algorithm, with rigorous polynomial sample-complexity and runtime bounds. 
We illustrate this with various numerical experiments demonstrating that even when the noise is weak enough that our guarantees do not apply, the algorithm can still track the evolution of local observables through to equilibrium, and with a demonstration that in the certified regime the technique still simulates evolutions with significant entanglement and magic. Finally, we show that, surprisingly, there exists a noisy metrology protocol with noise above the threshold for our method to be efficient at all times where local Heisenberg scaling can still be achieved.
\end{abstract}

\maketitle

\section{Introduction}
\label{sec:introduction}

Simulating a classical many-body system out of equilibrium is, at heart, easy: one draws individual trajectories at a cost polynomial in the number of degrees of freedom and averages over them, the paradigm behind Monte Carlo and molecular dynamics since the 1950s~\cite{Metropolis1953,Gillespie1977}. Quantum mechanics forecloses this route on structural grounds: the theory predicts how a probability-like object evolves, never what a \emph{single realization} does, so the density matrix of $n$ qubits costs $4^n$ real numbers, the very observation that led Feynman to propose quantum computers in 1981~\cite{Feynman1982}. Yet no theorem forbids efficient classical simulation of the dynamics physicists care about, and recent years have repeatedly narrowed celebrated quantum-advantage claims through cleverer classical algorithms~\cite{Arute2019,PanChenZhang2022,Kim2023,Tindall2024PRXQ,Begusic2024,King2025,Tindall2025,Morvan2024}. The boundary of classical simulability is a moving target, to be mapped rather than assumed.

Quantum Monte Carlo (QMC) is the classical workhorse for equilibrium many-body physics~\cite{Blankenbecler1981,Sandvik2010,Prokofev1998}, but it is obstructed by the \emph{sign problem}: negative weights make the statistical error of any unbiased estimator grow exponentially with system size~\cite{Loh1990}. This difficulty is provably hard to cure in general~\cite{TroyerWiese2005,Marvian2019}, though it can sometimes be eased by optimizing the representation~\cite{Hangleiter2020}. Real-time dynamics is generically worse, since $e^{-iHt}$ oscillates rather than decays~\cite{Muhlbacher2008,Cohen2015}; as Feynman noted, a local classical computer cannot simulate quantum mechanics because the ``probabilities'' it would need are signed~\cite{Feynman1982,Feynman1987}. Existing stochastic representations of quantum dynamics, such as trajectory unravelings~\cite{Dalibard1992}, phase-space methods~\cite{DrummondGardiner1980,Polkovnikov2010,DeuarDrummond2002}, and Hubbard--Stratonovich transformations~\cite{Kamenev2011}, all trade the wavefunction for a \emph{continuous} auxiliary field whose weight is unbounded, complex, or sign-changing, so the sign problem resurfaces as exponentially growing sampling noise.

A powerful way to unify this zoo of classical methods is the language of \emph{frames}~\cite{FerrieEmerson2008,FerrieEmerson2009}: overcomplete sets of operators $\{F_x\}$ in which a state, an observable, or the channel connecting them is expanded with real, possibly negative, quasiprobability coefficients $\lambda_x$. Ref.~\cite{Denzler2026} recently showed that a broad class of simulation strategies for noisy quantum circuits (stabilizer and dyadic-stabilizer decompositions, product-state expansions, Pauli back-propagation) are all instances of a single quasiprobability Monte Carlo scheme built on a chosen frame. The sampling cost is controlled by the one-norm $\|\lambda\|_1$ of the frame coefficients representing each gate, compounded gate by gate over the circuit. Optimizing the frame, or the generally non-unique coefficients representing a given operator in it, is then the classical analog of easing the sign problem~\cite{Hangleiter2020}: a circuit consisting of local gates with $\|\lambda\|_1=1$ is efficiently simulatable. This picture is, however, built gate by gate for discrete-time circuits, with a cost that compounds multiplicatively and in general grows exponentially with circuit depth.

Continuous-time dynamics carries an analogous quasiprobability structure, evaluated differently. Any generator, in any frame, defines a transfer matrix whose off-diagonal entries may be negative, and such a matrix is always representable exactly by a \emph{signed} continuous-time Markov chain (CTMC)~\cite{Vollering2020}, rather than by a chain of gate decompositions. Building on this fact, it was shown that quantum spin-chain dynamics is an exact CTMC on a suitably enlarged configuration space~\cite{Jin2026}, and that for open Lindbladian systems, local noise above a computable threshold removes every negative entry, so that the chain becomes an ordinary, polynomial-cost Markov process~\cite{Loio2026}.

\paragraph*{Summary of results.}
The present paper develops this continuous-time quasiprobability structure into a full frame formalism, extending the discrete, gate-by-gate construction of Ref.~\cite{Denzler2026} to arbitrary continuous-time generators. We work throughout in the Heisenberg picture, in which the observable is expanded in the frame and propagated, while the initial state enters only through a terminal readout; the equivalent Schr\"odinger-picture formulation is collected in Appendix~\ref{app:schrodinger}.

Our first result is an exact, Trotter-free Feynman--Kac  representation of the Heisenberg-picture evolution of an observable (Theorem~\ref{thm:signed-ctmc}). This mapping turns the evolution of an observable into a stochastic process where expectation values can be estimated by Monte Carlo sampling of signed jump trajectories through the frame labels that is utilized as a simulation strategy in Algorithm~\ref{alg:general-signed-ctmc}. The simulation is exact, though each trajectory now carries a weight that can grow as $e^{tV_{\max}}$, where $V_{\max}$ is a potential that quantifies to what degree the process fails to be stochastic. Unlike the discrete case, where the overhead compounds as a product over gates, the cost here is a single exponential in time, with a growth rate bounded above by $V_{\max}$ that depends on the choice of frame and gauge. When $V_{\max}=0$ the trajectory weights are trivial and the sign problem is absent.

We then specialize to the \emph{parity frame} of signed Pauli strings,
\[
     F_{s,P}=\tfrac12(\1+sP),
  \qquad s\in\{\pm1\},\quad P\in\Ptimes,
\]
where $\Ptimes$ is the set of $n$-qubit Pauli strings excluding the identity, and derive a necessary and sufficient condition for the existence of a gauge in which the transfer matrix of a unital Lindbladian is a \emph{bona fide} stochastic generator with no negative off-diagonal entries (Theorem~\ref{thm:exact-parity-criterion}).  Since by unitality the rows of the transfer matrix sum to zero this gauge has $V_{\max}=0$, so the Feynman--Kac weight is trivial and the representation is entirely free of the sign problem. The criterion then takes a particularly simple form in terms of a condition on the Pauli transfer matrix of the generator.

\begin{figure*}[t]
\centering
\includegraphics[width=\textwidth]{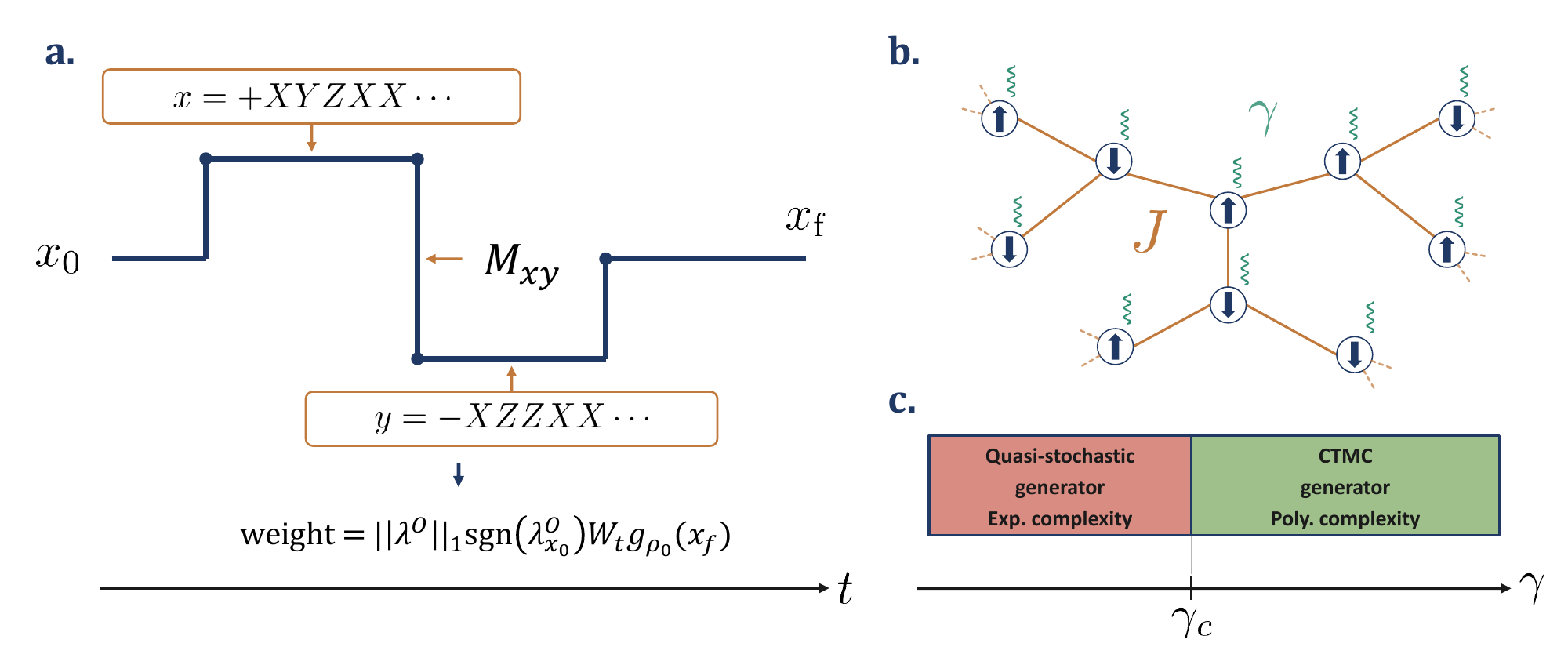}
\caption{
\textbf{Signed simulation of the parity-frame transfer matrix, and the
noise threshold that removes the sign.}
\textbf{a.} A single realization of the auxiliary jump process $X_t$
of Theorem~\ref{thm:signed-ctmc}, run in the parity frame
[Eq.~\eqref{eq:parity-frame-outline}]. The walker
starts at the signed Pauli label $x_0$, drawn with probability
$p_O(x_0)\propto|\lambda_{x_0}^O|$ from the frame expansion
$O=\sum_x\lambda_x^O F_x$ of the observable; here it jumps first to
$x=+XYZXX\cdots$ and then, at rate $|M_{xy}|$, to
$y=-XZZXX\cdots$, before the trajectory is stopped at $x_{\mathrm
f}$. Each jump contributes its sign
$\sigma_{xy}=\sgn(M_{xy})$ to the running sign $S_t$, and
together with the accumulated Feynman--Kac potential these combine
into the trajectory weight shown below the axis
to give the unbiased estimator
$Y_t$.
\textbf{b.} As a main application of the formalism we consider a spin chain with arbitrary couplings (in orange) in any dimension and local depolarizing noise with strength $\gamma$ (in green). \textbf{c.} Above a critical value $\gamma_c$ one transitions from a quasi-stochastic generator with worst case exponential complexity in space and time to a CTMC generator with polynomial complexity. 
}
\label{fig:signed-ctmc-schematic}
\end{figure*}

\begin{theorem}[Informal version of Theorem~\ref{thm:exact-parity-criterion}]
Let $\cL^\star$ be a unital Lindbladian in the Heisenberg picture with Pauli transfer matrix $\cL^\star(P)=\sum_{R\in\Ptimes} L_{PR}R$. Then the parity frame transfer matrix of $\cL^\star$ is representable as a stochastic generator if and only if
\[
    -L_{PP} \;\geq\; \sum_{R\in\Ptimes,\,R\neq P} |L_{PR}| \qquad \forall\, P\in\Ptimes .
\]
\end{theorem}
For coherent Pauli Hamiltonian evolution with general single-site unital noise, the criterion reduces to $3n$ locally checkable inequalities (Theorem~\ref{thm:exact-local-threshold}). We highlight the case of depolarizing noise.
\begin{corollary}[Informal version of Corollary~\ref{cor:local-depolarizing-noise}]
Let $H= \sum_a h_a Q_a$ with $h_a\in\mathbb R$ and $Q_a\in\Ptimes$, and consider
\[\cL^\star = i[H,\,\cdot\,] + \sum_j\cD_j^\star,\]
where $\cD_j^\star(R_j)=-\gamma_j R_j$ for $R_j \in \{X_j,Y_j,Z_j\}$ is single-site depolarizing noise of strength $\gamma_j$.Then the parity frame transfer of matrix of $\cL^\star$ is representable as a stochastic generator if and only if
\[
    \gamma_j\;\geq\; 2\sum_{a:\{Q_{a,j},R_j\}=0}|h_a|
    \qquad\forall j\in[n],\ R_j\in\{X_j,Y_j,Z_j\},
\]
where $Q_{a,j}$ is the Pauli factor of $Q_a$ on site $j$.
\end{corollary}
In particular, combined with Proposition~\ref{prop:general-complexity}, this  criterion implies explicit noise thresholds, on any interaction graph and in any dimension, above which there exists a simple algorithm which estimates the expectation values of Pauli observables with runtime polynomial in both the system size $n$, and the inverse of the desired precision $\varepsilon$. For Hamiltonians in which each site belongs to at most $\ell$ terms of strength at most $h$, it suffices that $\gamma_{\min}\ge 2h\ell$ (Corollary~\ref{cor:bounded-incidence-hamiltonians}); for power-law couplings on $D$-dimensional graphs with coupling exponent $\alpha>D$ it suffices that $\gamma_{\min}\ge 2Ch\,\zeta(\alpha-D+1)$, where $\zeta$ is the Riemann zeta function and $C$ is a constant that depends on $D$ and the Hamiltonian (Corollary~\ref{cor:power-law-hamiltonians}). Below threshold the representation remains exact, but the worst case bound on the sampling overhead generically grows as $e^{2tV_{\max}}$, so the criterion quantifies the sign problem in this frame rather than just flagging its presence (Fig.~\ref{fig:signed-ctmc-schematic}c).

We illustrate the method on disordered transverse-field Ising dynamics with local depolarizing noise on random $3$-regular graphs, where the expander structure is expected to challenge tensor-network methods (Sec.~\ref{sec:numerics-expander}). With noise $\gamma_i = \alpha\,\gamma_{c,i}$ (where $\gamma_{c,i}$ is the noise rate satisfying the bound in Corollary~\ref{cor:local-depolarizing-noise}), the algorithm tracks a local observable on up to $n = 10^4$ qubits, both above threshold ($\alpha \ge 1$) and below it ($\alpha < 1$). Below threshold we observe that the mean Feynman--Kac weight $e^{\Gamma_t}$ is nearly system size-independent at short times but grows with time and system size as the Pauli strings spread (Fig.~\ref{fig:expander-response}b), so the overhead depends on both the distance below threshold and the operator spreading. This suggests that the worst possible growth rate $V_{\max}$ is often overly pessimistic when the task is to estimate local observables. Above threshold, the same framework simulates mixed states with both nonstabilizer magic and extensive distillable entanglement: for $n = 200$ we certify a magic-witness violation $\langle W_{ab}\rangle - 1 \approx 0.099$ coexisting with up to $0.43$ ebits per qubit over an initial time window (Fig.~\ref{fig:expander-resources}).

Finally, we demonstrate efficient stochastic simulation of parameter estimation in an interacting many-body system. Determining how the estimation uncertainty scales with system size can be computationally demanding because it requires calculating the response of the interacting dynamics to the unknown parameter. In the absence of noise, quantum protocols can attain Heisenberg-limited precision, which improves with system size faster than the standard quantum limit. Noise can degrade or erase this advantage. We show that the estimation uncertainty retains local Heisenberg scaling at noise levels that permit efficient stochastic simulation, and we use our method to quantify that uncertainty. 

To the best of our knowledge, this is the first continuous-time algorithm that estimates unbiased expectation values of local observables under many-body Lindbladian dynamics by classical Monte Carlo sampling of signed Pauli strings, with a necessary and sufficient positivity criterion and rigorous polynomial guarantees above an explicit noise threshold.

\paragraph{Comparison with prior work.}
Our results should be contrasted with gate-based, discrete-time Pauli-propagation algorithms~\cite{Aharonov2023,Schuster2024,Angrisani2024}, whose polynomial-time guarantees are tied to a specific gate decomposition and rely on truncating the Pauli expansion, with an error controlled by a truncation parameter. Our guarantee instead holds at every finite time above threshold, with no expansion parameter to control. The construction requires no Trotterization or truncation: a single signed Pauli label is propagated as an ordinary continuous-time jump process, and the resulting estimator is unbiased and non-asymptotically bounded at every evolution time above our explicit threshold. It is complementary to tensor-network methods, whose cost is set by entanglement rather than by noise.

Compared to recent deterministic Heisenberg-picture propagation algorithms, such as \cite{facelli2026fastconvergencepropagationalgorithms} and the sparse, Trotterized Pauli propagation of \cite{angrisani2026dissipationacceleratesquantumclassical}, our continuous-time frame approach offers distinct advantages in unbiasedness, memory footprint, and worst-case state guarantees. Whereas both propagation methods incur systematic time-discretization and operator-truncation errors that must be controlled by tuning step sizes and cutoffs, our Gillespie-based Monte Carlo algorithm requires no Trotterization or truncation, yielding a strictly unbiased estimator at every finite evolution time. In addition, deterministic propagation must store and update an expanding operator representation---either up to $n^{O(l)}$ monomial coefficients (where $l$ is the support of the observable being estimated) or a growing dictionary of merged Pauli strings---whereas our method avoids memory-intensive operator expansions by propagating only a single signed Pauli string per trajectory. Furthermore, the error bounds of both \cite{facelli2026fastconvergencepropagationalgorithms,angrisani2026dissipationacceleratesquantumclassical} establish normalized Frobenius error bounds, which do not by themselves provide a dimension-independent expectation-value guarantee for fixed input states, whereas ours provides worst-case, fixed-state expectation-value guarantees for any efficiently queryable initial state (including product and stabilizer states) with a strictly polynomial $O(1/\varepsilon^2)$ sample complexity above threshold. A disadvantage of our approach is that it is only provably efficient above a constant noise threshold, whereas Ref.~\cite{angrisani2026dissipationacceleratesquantumclassical} obtains a polynomial time algorithm under arbitrarily weak fixed dissipation when its assumptions are satisfied.

The paper is organized as follows. Section~\ref{sec:general-framework} develops the frame formalism and the Feynman--Kac representation. Section~\ref{sec:pauli-parity} derives the parity-frame positivity criterion and its noise thresholds. Section~\ref{sec:numerics-expander} provides numerical explorations of the method and Section~\ref{sec:metrology} applies our framework to quantum metrology.

\section{Continuous-time simulation with frames}
\label{sec:general-framework}

We begin by developing a continuous-time simulation strategy for quantum dynamics based on
frame representations of operators.
For all practical purposes, a frame can be thought of as a generalization of a basis, in which we only require that any operator can be decomposed in terms of its elements. The resulting algorithm is then a continuous-time Markov chain (CTMC) whose configuration space is indexed by the frame labels, and both the CTMC and its simulation complexity depend on the choice of frame. An important point, made precise below, is that in general the transition rates of this Markov chain need not be positive~\cite{Jin2026}, nor its row sums conservative, and it is this signed CTMC that lies at the heart of the simulation complexity. A second important point is that the classical Markov chain representing a given generator is in general \emph{not unique}, reflecting the fact that the chosen frame may be overcomplete: as Subsection~\ref{sec:gauge-transform} shows, different choices among the equivalent Markov chains -- different \emph{gauges} -- can reduce, or in favorable cases entirely remove, the sign problem.

Let $\cH = (\mathbb C^2)^{\otimes n}$ be the Hilbert space of $n$ qubits, and let $\mathcal{B}(\cH)$ be the set of linear operators acting on $\cH$. We denote by $\cL$ a Lindblad generator in the Schr\"odinger picture and by $\cL^\star$ its Hilbert--Schmidt adjoint, which generates the Heisenberg-picture evolution of observables. Trace preservation of $e^{t\cL}$ is equivalent to $\cL^\star(\1)=0$, whereas the additional condition
$\cL(\1)=0$ means that the evolution is \emph{unital}.
For an initial state $\rho_0$ and a Hermitian observable $O$, our
task is to compute
\begin{equation}
    \langle O\rangle_t
    :=\Tr\!\left[Oe^{t\cL}(\rho_0)\right]
    =\Tr\!\left[\rho_0\,e^{t\cL^\star}(O)\right].
    \label{eq:observable-task}
\end{equation}
We use the second form throughout: the observable is propagated by $e^{t\cL^\star}$, and the initial state is only queried at the end. This choice is natural for the applications we have in mind, in which $O$ is a sparse combination of Pauli strings and $\rho_0$ is a state, such as a product or stabilizer state, whose Pauli expectation values are easy to evaluate (See Appendix~\ref{app:stabilizer-terminal}). The same construction applies, \emph{mutatis mutandis}, to the Schr\"odinger picture forward propagation of the state; we collect the corresponding statements in Appendix~\ref{app:schrodinger}.

\subsection{Frames and transfer matrices}

Following \cite{ Denzler2026}, we define a
\emph{frame} as a set of operators
\begin{equation}
    \cF=\{F_x:x\in\cX\}
\end{equation}
that spans $\cB(\cH)$. We take $\cX$ to be finite and the frame elements
to be Hermitian. We place no restrictions on their linear dependence,
and refer to a linearly dependent frame as \emph{overcomplete}. Any
operator $A\in\cB(\cH)$ has an expansion
\begin{equation}
    A=\sum_{x\in\cX}\lambda_x^A F_x,
    \label{eq:expansion-A-F}
\end{equation}
which need not be unique. This non-uniqueness is a feature rather than a nuisance: among all valid expansions of the same operator, some will turn out to carry a much smaller sampling overhead than others, and it is this freedom that the gauge transformations of Subsection~\ref{sec:gauge-transform} exploit. Note that for Hermitian $A$, the coefficients can be
chosen real. Similarly, the generator $\cL^\star$, which preserves Hermiticity, can be expressed as
\begin{equation}
    \cL^\star(F_x)=\sum_{y\in\cX}M_{xy}F_y,
    \label{eq:transfer-matrix}
\end{equation}
where the real matrix $M$ is a \emph{frame transfer matrix}
of $\cL^\star$. Our convention is that the first index labels the source
frame element.

If a transfer matrix is a genuine CTMC generator, that is,
\begin{equation}
    M_{xy}\geq0\quad(x\neq y),
    \qquad \sum_yM_{xy}=0,
    \label{eq:stoch-gen-prop}
\end{equation}
then $(e^{tM})_{xy}$ is the probability of transitioning from $x$ to $y$
in time $t$. Indeed, in this case the matrix exponential of $M$ is nothing but the familiar heat kernel of an ordinary continuous-time Markov chain, and no signs or importance weights ever enter the simulation. One can therefore simulate trajectories, for example by
Gillespie's algorithm~\cite{gillespie2007stochastic} (reviewed in Appendix~\ref{app:gillespie}), rather than forming the full matrix exponential.

In general, a transfer matrix can have negative off-diagonal entries or
nonzero row sums. We refer to such real transfer matrices as
\emph{quasi-stochastic generators}. For overcomplete frames, the
nonuniqueness of the representation can sometimes be used to obtain a
CTMC generator, or at least to reduce the overhead of a signed
representation. Positivity of the off-diagonal entries and zero row
sums are separate requirements; we reserve the term \emph{CTMC
generator} for matrices satisfying both.

\subsection{A signed continuous-time representation of
\texorpdfstring{$e^{tM}$}{exp(tM)}}
\label{subsec:signed-ctmc}

This subsection makes precise a simple idea: even when the transfer matrix $M$ fails to be a genuine CTMC generator, its matrix exponential (and thus the quantum process) can still be written as an expectation over an auxiliary, always-positive-rate Markov chain, at the price of carrying an extra sign and an extra exponential weight along each sampled trajectory.
For a real matrix $M$, define, for $x\neq y$,
\begin{equation}\label{eq:q-from-M}
    q_{xy}=|M_{xy}|,
    \qquad q_x=\sum_{y\neq x}q_{xy}
\end{equation}
and
\begin{equation}
    \sigma_{xy}=\sgn(M_{xy}), \qquad V_x=M_{xx}+q_x.
    \label{eq:feynman-kac-potential}
\end{equation}
Let $X_t$ be the CTMC with jump rates $q_{xy}$, and let $S_t$ be the
product of the signs $\sigma_{xy}$ encountered along the path, with
$S_0=1$. We then apply finite-state
Feynman--Kac representations
\cite{FitzsimmonsPitman1999FeynmanKac,DelMoral2004FeynmanKac} to construct an equality between $e^{t\cL^\star}(F_x)$ and a weighted expectation of trajectories drawn from the process described by $q$. We prove this in
Appendix~\ref{app:signed-ctmc-proof}.

\begin{theorem}[Signed CTMC/Feynman--Kac representation]
\label{thm:signed-ctmc}
Let $M$ be any real matrix satisfying the equation $\cL^\star(F_x) = \sum_{y}M_{xy}F_y$ and define $X_t$, $S_t$, and $V$ as above, in accordance with this $M$. Then
\begin{equation}
    e^{t\cL^\star}(F_x)=\E_{X_0=x}\!\left[W_tF_{X_t}\right].
    \label{eq:operator-valued-frame-trajectory}
\end{equation}
where
\begin{equation}
    W_t:=S_t\exp\!\left(\int_0^tV_{X_u}\,du\right).
    \label{eq:general-trajectory-weight}
\end{equation}
\end{theorem}
\noindent This greatly simplifies when $M$ is already a genuine CTMC generator, as in this case $W_t=1$.
\medskip

To apply this to observable estimation, expand the observable in the frame and define a function $g_{\rho_0}$ that gives the expectation of a frame element in the initial state
\begin{equation}
O = \sum_x\lambda^O_xF_x,\qquad g_{\rho_0}(y) := \Tr[\rho_0F_y].\label{eq:A-and-gB}
\end{equation}
Next, define a distribution over the frame elements of the observable expansion via
\begin{equation}
p_O(x):= \frac{|\lambda_x^O|}{\|\lambda^O\|_1},\qquad \|\lambda^O\|_1:= \sum_x |\lambda_x^O|.
\label{eq:initial-distribution}
\end{equation}
This permits a construction of an unbiased estimator for \eqref{eq:observable-task}. First sample an initial frame element $X_0$ from the distribution in Eq.~\eqref{eq:initial-distribution}, and then use this as an input to the stochastic process defined by $q$ utilized in Theorem~\ref{thm:signed-ctmc}. Finally, evaluate the expectation of the terminal frame element $F_{X_t} $ with the state $\rho_0$ via evaluating $g_{\rho_0}(X_t)$, all while keeping track of the accumulated signs and exponential weights. This is recorded in the following corollary.
\begin{corollary}
    Let $M$ be any real matrix satisfying the equation $\cL^\star(F_x) = \sum_{y}M_{xy}F_y$ and define $X_t$, $S_t$, and $V$ according to the process $q$ derived from $M$ as in Eqs.~\eqref{eq:q-from-M} and~\eqref{eq:feynman-kac-potential}. Then
    \begin{equation}
        \Tr[\rho_0e^{t\cL^\star}(O)] = \mathbb E_{X_0\sim p_O}[Y_t]
    \end{equation}
    where
    \begin{equation}\label{eq:general-estimator}
    Y_t = \sgn(\lambda^O_{X_0})\|\lambda^O\|_1 W_tg_{\rho_0}(X_t).
\end{equation}
\end{corollary}
\begin{proof}
Observe:
\begin{align*}
       & \Tr[\rho_0e^{t\cL^\star}(O)] \\
     = & \sum_{x}\frac{|\lambda_x^O|}{\norm{\lambda^O}_1} \sgn(\lambda_x^O) \norm{\lambda^O}_1\Tr[\rho_0e^{t\cL^\star}(F_x)]\\
      = & \sum_{x}p_O(x)\mathbb E_{X_0=x}\left[\sgn(\lambda_x^O) \norm{\lambda^O}_1W_t\Tr[\rho_0F_{X_t}]\right]  \\
       = & \mathbb E_{X_0\sim p_O}\left[\sgn(\lambda_{X_0}^O) \norm{\lambda^O}_1W_tg_{\rho_0}(X_t)\right].
\end{align*}
 
\end{proof}

From the above we can see that even in the positive-rate case, an efficient implementation requires three ingredients:
efficient sampling from $p_O$, efficient simulation of the
trajectory and evaluation of $g_{\rho_{0}}(X_t)$, and a polynomially bounded normalization
\begin{equation}
    \|\lambda^O\|_1\max_y|g_{\rho_0}(y)|= \mathcal{O}(\mathrm{poly}(n)).\label{eq:estimator-normalization}
\end{equation}

\begin{remark}\label{rem:V-contributors}
The signed exponential factor in $W_t$ can lead to a large simulation
overhead. There are two contributions to its potential. Define the
row sum and total off-diagonal row negativity by
\begin{equation}
    m(x):=\sum_yM_{xy},
    \qquad
    r^-(x):=\frac12\sum_{y\neq x}(|M_{xy}|-M_{xy}).
\end{equation}
Then
\begin{equation}
    V_x
    =M_{xx}+\sum_{y\neq x}|M_{xy}|
    =m(x)+2r^-(x).
    \label{eq:Vx-m-r}
\end{equation}
Thus nonnegative off-diagonal entries remove the jump signs, but remove
the Feynman--Kac weight only when the row sums also vanish.
\end{remark}

\subsection{General algorithm and simulation cost}
\label{subsec:general-cost}

The estimator of Eq.~\eqref{eq:general-estimator} is evaluated by simulating the proposal chain $X_t$ of Theorem~\ref{thm:signed-ctmc} with Gillespie's algorithm~\cite{gillespie2007stochastic}. In its standard form, Gillespie's algorithm samples a continuous-time Markov chain exactly and without a time discretization: in state $x$ the chain waits for a holding time drawn from $\operatorname{Exp}(q_x)$, where $q_x$ is the total exit rate, and then jumps to $y\neq x$ with probability $q_{xy}/q_x$. Here the rates are the absolute values $q_{xy}=|M_{xy}|$, and we additionally track the two path functionals that carry the sign problem, the accumulated sign $S_t$ and the accumulated potential $\Gamma_t=\int_0^tV_{X_u}\,du$. The routine, given in Appendix~\ref{app:gillespie}, returns $(X_t,S_t,\Gamma_t)$, from which $W_t=S_te^{\Gamma_t}$. When $M$ is a genuine CTMC generator, $S_t=1$ and $\Gamma_t=0$, and it reduces to ordinary Gillespie sampling. Algorithm~\ref{alg:general-signed-ctmc} wraps this routine into the full estimator.

\begin{algorithm}[H]
\caption{Signed CTMC Monte Carlo estimator for $\Tr\!\big(\rho_0\,e^{t\cL^\star}(O)\big)$}
\label{alg:general-signed-ctmc}
\begin{algorithmic}[1]
\Require Sampler for $p_O$ (returning $x_0$ and $\sgn(\lambda^O_{x_0})$), the norm $\|\lambda^O\|_1$, terminal function
$g_{\rho_0}$, row access to $M$, final time $t$, number of trajectories $N$
\For{$k=1,\ldots,N$}
    \State Draw $x_0\sim p_O$
    \State $(x_t,S_t,\Gamma_t)\gets\textsc{Gillespie}(x_0,t)$
           \Comment{Algorithm~\ref{alg:Gillespie}}
      \State $W_t \gets S_te^{\Gamma_t}$
    \State $Y_k\gets\|\lambda^O\|_1\,\sgn(\lambda^O_{x_0})\,W_t\,g_{\rho_0}(x_t)$
\EndFor
\State \Return $N^{-1}\sum_{k=1}^{N}Y_k$
\end{algorithmic}
\end{algorithm}

To analyze the runtime we make the following sparse access assumption on $M$: on input $x$, an oracle returns $M_{xx}$ and the nonzero off-diagonal entries $\{(y,M_{xy})\}$ of row $x$ in time $T_{\rm row}(x)$. With $d(x)$ the number of such entries, we define the worst-case cost of one step of the Gillespie loop as
\begin{equation}
    C_M:=\max\Bigl\{1,\ \max_{x}\bigl(T_{\rm row}(x)+d(x)\bigr)\Bigr\}.
\end{equation}
This includes converting the row into the rates $q_{xy}$ and updating the sign and potential. We also define
\begin{align*}
    &q_{\max}:=\max_x\sum_{y\neq x}|M_{xy}|,
    \qquad
    V_{\max}:=\max_xV_x,\\
    &g_{\max}:=\max_x|g_{\rho_0}(x)|,
\end{align*}
and let $T_{\rm samp}$ be the time to draw $x_0\sim p_O$ together with its sign, and $T_g$ the time to evaluate $g_{\rho_0}$ on any label. The norm $\|\lambda^O\|_1$ is assumed known.

\begin{proposition}[Complexity of the signed CTMC estimator]
\label{prop:general-complexity}
Let $\eps>0$ and $\delta\in(0,1)$, and set
\begin{equation}
    Y_{\max,t}:=\|\lambda^O\|_1\,g_{\max}\,e^{tV_{\max}},
    \qquad
    N:=\left\lceil\frac{2Y_{\max,t}^2}{\eps^2}\log\frac{4}{\delta}\right\rceil .
    \label{eq:general-sample-complexity}
\end{equation}
Then Algorithm~\ref{alg:general-signed-ctmc} is unbiased, with $\E[Y_k]=\langle O\rangle_t$, and with probability at least $1-\delta$ its output is within $\eps$ of this value and its total runtime is
\begin{equation}
    \mathcal O\!\Bigg(N\Bigg[
       T_{\rm samp}+T_g
       +C_M\left(1+tq_{\max}+\log\frac{2N}{\delta}\right)
       \Bigg]\Bigg).
    \label{eq:general-total-runtime}
\end{equation}
\end{proposition}
\medskip

\noindent We prove this in Appendix~\ref{app:gillespie}.

\subsection{Gauge optimization and row conservation}
\label{sec:gauge-transform}

We now explain how the nonuniqueness of a frame transfer matrix can be used to reduce the
simulation cost. This property will be leveraged extensively in the parity frame we introduce in the following section. If $M$ is a transfer matrix of $\cL^\star$, then any matrix
$M+\Lambda$ satisfying
\begin{equation}
    \sum_y\Lambda_{xy}F_y=0
    \qquad\text{for every }x\in\cX
    \label{eq:general-gauge-kernel}
\end{equation}
is another transfer matrix of $\cL^\star$. We call $\Lambda$ a
\emph{gauge transformation}. Such transformations can reduce the
negative-rate contribution $r^-(x)$ to $V_x$ ; they also change which labels
are visited by the proposal process. Searching over gauge transformations is therefore the continuous-time analogue of choosing a better stabilizer or dyadic decomposition in the discrete-time setting: the underlying physics is completely unchanged, yet the classical simulation cost can differ enormously between two equally valid choices of $M$.

\paragraph*{Equal-trace frames and unital Lindbladians in the Heisenberg picture.} We conclude this section with a discussion of the limitations of the Heisenberg picture for the type of frame we will be considering in this paper. 
Suppose $\Tr[F_x]=f\neq0$ for every $x$, as will be the case for the parity frame. Taking the trace of
Eq.~\eqref{eq:transfer-matrix} gives
\begin{equation}
    m(x)=\sum_yM_{xy}
    =f^{-1}\Tr[\cL^\star(F_x)]
    =f^{-1}\Tr[F_x\new{\,}\cL(\1)].
    \label{eq:equal-trace-row-sum}
\end{equation}
Because the frame spans the operator space, all row sums vanish if and
only if $\cL(\1)=0$ , i.e., if and only if the Lindbladian is unital. Moreover, taking the trace in
Eq.~\eqref{eq:general-gauge-kernel} shows that every gauge transformation
has zero row sums. Thus, for an equal-trace frame, gauge transformations
cannot change $m(x)$. It follows that with equal trace frames and non-unital Lindbladians there is an unavoidable contribution to the potential $V$ from Theorem~\ref{thm:signed-ctmc}. It is for this reason that we restrict our analysis in the main text below to unital Lindbladians.

\section{The Pauli-parity frame}\label{sec:pauli-parity}

We now introduce the Pauli-parity frame, whose elements are projectors onto the $+1$ and $-1$ eigenspaces of a Pauli string, and characterize precisely when a Heisenberg-picture generator
has a transfer matrix with nonnegative off-diagonal entries in this frame. Specializing to
coherent Pauli dynamics with single-site unital noise then yields locally checkable conditions that characterize when the dynamics admits a genuine CTMC generator. We then apply this to bounded-incidence and long-range Hamiltonians subject to depolarizing noise.

Let $\cP_n=\{\1,X,Y,Z\}^{\otimes n}$ denote the Hermitian Pauli
strings, with a fixed choice of positive phase, and let
$\Ptimes=\cP_n\setminus\{\1\}$. Define the frame $\cF$ via the operators
\begin{equation}
  F_{s,P}=\frac12(\1+sP),
  \qquad s\in\{\pm1\},\quad P\in\Ptimes.
  \label{eq:parity-frame-outline}
\end{equation}
These operators form a frame, since
\begin{equation}\label{eq:info-complete}
  P=F_{+,P}-F_{-,P},
  \qquad
  \1=F_{+,P}+F_{-,P}
\end{equation}
for any $P\in\Ptimes$. All elements have trace $2^{n-1}$, so the discussion of equal-trace frames in Sec.~\ref{sec:gauge-transform} applies. The following lemma  characterizes the
gauge freedom of this frame.

\begin{lemma}[Gauge kernel of the parity frame]
\label{lem:parity-gauge-kernel}
For each fixed source row $(r,R)$, all $\Lambda$ satisfying
$\sum_{s,P}\Lambda_{(r,R)(s,P)}F_{s,P}=0$ are characterized by the
following constraints:
\begin{align*}
    \sum_{s\in\{+1,-1\},\,P\in\Ptimes}\Lambda_{(r,R)(s,P)}=0
\end{align*}
and
\begin{align*}
    \Lambda_{(r,R)(+1,P)}=\Lambda_{(r,R)(-1,P)}
    \qquad\text{for every }P\in\Ptimes.
\end{align*}
\end{lemma}

\noindent We prove the above in Appendix~\ref{app:gauge-kernel}. Intuitively, the lemma says that the only freedom available within a single row of the parity frame is to add an \emph{equal} amount to the $+1$ and $-1$ labels attached to a given target Pauli string. One can never shift weight between the two signs of the same string. These additions, summed over all target strings, must cancel in total. Gauge freedom therefore moves weight \emph{between different Pauli strings} but not between the two parities of a single one; we exploit this gauge in the proof of Theorem~\ref{thm:exact-parity-criterion} below to optimally cancel negative rates.

\subsection{Exact parity-frame positivity criterion}
\label{subsec:exact-parity-criterion}
The Pauli transfer matrix of a unital Heisenberg generator takes the form
\begin{equation}
    \cL^\star(P)=\sum_{R\in\Ptimes}L_{PR}R,
    \qquad \text{for }P\in\Ptimes,
    \label{eq:heisenberg-parity-pauli-transfer}
\end{equation}
 where unitality $\cL(\1)=0$ precludes the expansion from having an identity component and the coefficients $L_{PR}$ are real.  
By linearity and the application of Eq.~\eqref{eq:info-complete}, the action on a frame element is
\begin{align}
\cL^\star(F_{s,P})
    =&\frac s2\sum_{R\in\Ptimes}L_{PR}R\label{eq:parity-action-1}\\
     =& \sum_{r\in\{-1,1\}}\sum_{R\in \cP_n^\times}\frac{sr
     }2 L_{PR} F_{r,R}.\label{eq:parity-action}
\end{align}

 The theorem below shows that a nonnegative representation is possible precisely when there is enough magnitude on the $L_{PP}$ term to absorb all of the off diagonal Pauli terms. 

\begin{theorem}[Exact parity-frame positivity criterion]
\label{thm:exact-parity-criterion}
There exists a gauge in which the frame transfer matrix
$M$ of $\cL^\star$ has nonnegative off-diagonal entries if and only if
\begin{equation}
    -L_{PP}\;\geq\;\sum_{R\in \cP_n^\times,R\neq P} |L_{PR}|
    \qquad\text{for every }P\in\Ptimes.
    \label{eq:general-parity-condition}
\end{equation}
\end{theorem}

This theorem constitutes one of our main results. In plain terms, it states that a sign-problem-free continuous-time simulation exists in the parity frame if and only if, for every Pauli string, the diagonal decay rate is large enough to dominate the total rate of genuine Pauli-changing jumps out of that string. Remarkably, this simple diagonal-dominance-type condition turns out to be not just sufficient but also necessary.

\begin{proof}
\emph{Sufficiency.} Equation~\eqref{eq:parity-action} gives a canonical transfer matrix
\begin{equation}
    M^0_{(s,P)(r,R)}
    =\frac {sr}2\,L_{PR}.\label{eq:canonical-M}
\end{equation}
Set 
\begin{equation}
    \kappa(P) = \sum_{R\in\cP_n^\times, R\neq P}|L_{PR}|.\label{eq:kappa-def}
\end{equation}
To eliminate the negative entries with $R\neq P$, add the gauge transformation
\begin{equation}
    \Lambda_{(s,P)(r,R)}
    =\begin{cases}
        \frac12|L_{PR}|,&R\neq P,\\[1mm]
        -\frac12\kappa(P),&R=P.
    \end{cases}
    \label{eq:canonical-gauge-xform}
\end{equation}
Its entries are independent of the target sign $r$ and sum to zero over each row, so by
Lemma~\ref{lem:parity-gauge-kernel} $M=M^0+\Lambda$ is again a
transfer matrix of $\cL^\star$. Its entries are
\begin{align}
    M_{(s,P)(r,R)}
    &=\frac{|L_{PR}|+rs\,L_{PR}}{2},
    \qquad R\neq P,
    \label{eq:general-parity-off-axis}\\
    M_{(s,P)(-s,P)}
    &=\frac{-L_{PP}-\kappa(P)}{2},
    \label{eq:general-parity-flip}\\
    M_{(s,P)(s,P)}
    &=\frac{L_{PP}-\kappa(P)}{2}.
    \label{eq:general-parity-diagonal}
\end{align}
The entries~\eqref{eq:general-parity-off-axis} equal $|L_{PR}|$ for $r=s\,\sgn(L_{PR})$ and vanish otherwise. The only possibly negative off-diagonal entry is therefore the flip~\eqref{eq:general-parity-flip}, which is nonnegative for both $s=\pm1$ exactly when Eq.~\eqref{eq:general-parity-condition} holds.

\emph{Necessity.} Let $M$ be the transfer matrix in the appropriate gauge with nonnegative off-diagonal entries. Fix a source row $(s,P)$ and
write $a_{r,R}:=M_{(s,P)(r,R)}$. Comparing the identity and Pauli
coefficients of $\mathcal{L}^\star(F_{s,P})=\sum_{r,R}a_{r,R}F_{r,R} =\sum_{r,R}\frac{a_{r,R}}{2}(\mathbb I + rR) $ with Eq.~\eqref{eq:parity-action-1}
gives
\begin{equation}
    \sum_{r,R}a_{r,R}=0,
    \qquad
    a_{+,R}-a_{-,R}=s\,L_{PR}.
    \label{eq:general-parity-coefficient-matching}
\end{equation}
For $R\neq P$, both $a_{\pm,R}$ are off-diagonal and hence nonnegative, so
$a_{+,R}+a_{-,R}\geq|L_{PR}|$. On the diagonal element, $a_{s,P}-a_{-s,P}=L_{PP}$. Consequently,
\begin{align}
    -L_{PP}
    &=2a_{-s,P}+\sum_{R\neq P}(a_{+,R}+a_{-,R})
    \geq\kappa(P),
\end{align}
where we used $a_{-s,P}\geq0$.
\end{proof}
\medskip

It is worth emphasizing that the gauge choice $\Lambda$ is the best one for this frame, independently of which Pauli transfer matrix is considered.

\subsection{Coherent Pauli dynamics with general single-site noise}
\label{subsec:general-single-site-noise}
\label{sec:applications}

Consider the Heisenberg generator
\begin{equation}
    \cL^\star
    =i[H,\cdot]+\sum_{j=1}^n\cD_j^\star,
    \qquad H=\sum_a h_aQ_a,
    \label{eq:general-single-site-generator}
\end{equation}
where the $Q_a$ are distinct nonidentity Pauli strings and each
$\cD_j^\star$ is a Heisenberg picture dissipator acting only on
site $j$. We further assume that $\cD_j(\1)=0$ for every $j$ so that the noise is unital, but not necessarily diagonal in the Pauli
basis. The picture to keep in mind is a spin chain, or more general lattice, with arbitrary local noise on every site and an arbitrary Pauli Hamiltonian coupling those sites together; the theorem below isolates exactly how strong the local noise on each site must be, relative to the Hamiltonian couplings that act through it, for the parity frame to remain sign-problem-free. Write
\begin{equation}
    Q_a=\bigotimes_{j=1}^nQ_{a,j},
    \qquad Q_{a,j}\in\{\1,X,Y,Z\}.
\end{equation}
where henceforth the set $\{X,Y,Z\}$ will be implicitly identified as single qubit Paulis associated to the site of interest (site $j$ above).

At each site, combine the noise with all Hamiltonian terms
supported only on that site:
\begin{equation}
    \cG_j
    :=\cD_j^\star
      +\sum_{a:\supp(Q_a)=\{j\}}ih_a[Q_a,\cdot].
\end{equation}
This map annihilates the identity and preserves the traceless
one-site operators. Define its real $3\times3$ matrix by
\begin{equation}
    \cG_j(R)
    =\sum_{S\in\{X,Y,Z\}}G^{(j)}_{RS}S_j,
    \qquad R\in\{X,Y,Z\},
    \label{eq:local-generator-block}
\end{equation}
and, for each $R\in\{X,Y,Z\}$, the local margin
\begin{equation}
    m_j(R)
    :=-G^{(j)}_{RR}
      -\sum_{\substack{S\in\{X,Y,Z\}\\S\neq R}}
         |G^{(j)}_{RS}|.
    \label{eq:local-single-site-margin}
\end{equation}

The following theorem gives an efficiently checkable certificate of whether or not the dynamics admits a CTMC generator.
\begin{theorem}[General single-site noise]
\label{thm:exact-local-threshold}
The Pauli-parity
frame admits a CTMC generator for $\cL^\star$ in Eq.~\eqref{eq:general-single-site-generator} if and only if the following $3n$ inequalities hold:
\begin{equation}
    m_j(R)
    \geq
    2\sum_{\substack{
       a:|\supp(Q_a)|\geq2\\
       \{Q_{a,j},R\}=0
    }}|h_a|
    \qquad \forall j\in[n],\ R\in\{X,Y,Z\}.
    \label{eq:general-single-site-condition}
\end{equation}
\end{theorem}

\begin{proof}
Fix $P=\bigotimes_jP_j\in\Ptimes$.
Since $\cG_j(\1)=0$, sites outside $\supp(P)$ do not
contribute. For $j\in\supp(P)$,
\begin{equation}
    \cG_j(P)
    =\sum_{S\in\{X,Y,Z\}}
       G^{(j)}_{P_jS}P^{j\to S},
    \label{eq:local-block-on-global-pauli}
\end{equation}
where $P^{j\to S}$ is obtained from $P$ by replacing its factor
at site $j$ by $S$.
For every Hamiltonian term of weight at least two that
anticommutes with $P$, write
$iQ_aP=\eta_{a,P}R_{a,P}$ with
$\eta_{a,P}\in\{\pm1\}$ and $R_{a,P}\in\Ptimes$. Since $i[Q_a,P]=2iQ_aP$ for anticommuting and zero for commuting strings,
\begin{equation}
    \cL^\star(P)
    =\sum_{j\in\supp(P)}\cG_j(P)
    +2\sum_{\substack{
         a:|\supp(Q_a)|\geq2\\
         \{Q_a,P\}=0
      }}
      h_a\eta_{a,P}R_{a,P}.
    \label{eq:interaction-action-general-noise}
\end{equation}
The interaction terms have no diagonal Pauli coefficient, so
$L_{PP}=\sum_{j\in\supp(P)}G^{(j)}_{P_jP_j}$.
The off-diagonal Paulis $P^{j\to S}$ are distinct and
differ from $P$ at exactly one site. In contrast, $R_{a,P}$
differs from $P$ at every site in $\supp(Q_a)$, hence at least
two sites, and distinct Hamiltonian terms give
distinct outputs. Thus no coefficients combine, and setting $\kappa(P)$ as in Eq.~\eqref{eq:kappa-def} we have 
\begin{equation}
    \kappa(P)
    =\sum_{j\in\supp(P)}
        \sum_{S\neq P_j}
        |G^{(j)}_{P_jS}|
    +2\!\!\sum_{\substack{
       a:|\supp(Q_a)|\geq2\\
       \{Q_a,P\}=0
    }}\!\!|h_a|.
    \label{eq:general-single-site-kappa}
\end{equation}
By Theorem~\ref{thm:exact-parity-criterion}, a CTMC generator therefore exists exactly when
\begin{equation}
    \sum_{j\in\supp(P)}m_j(P_j)
    \geq
    2\!\!\sum_{\substack{
       a:|\supp(Q_a)|\geq2\\
       \{Q_a,P\}=0
    }}\!\!|h_a|
    \qquad\forall P\in\Ptimes.
    \label{eq:general-single-site-global-condition}
\end{equation}

Necessity of Eq.~\eqref{eq:general-single-site-condition}
follows by taking $P=R$ (where $R$ is a single site Pauli on site $j$) in
Eq.~\eqref{eq:general-single-site-global-condition}.
For sufficiency, note that if $Q_a$ anticommutes with $P$, their local factors must
anticommute on at least one site of $\supp(P)$, so using Eq.~\eqref{eq:general-single-site-condition} at each $j\in\supp(P)$ gives:
\begin{align*}
    &2\sum_{\substack{
       a:|\supp(Q_a)|\geq2\\
       \{Q_{a},P\}=0
    }}|h_a|\\
    \leq&2 \sum_{j\in\supp(P)} \sum_{\substack{
       a:|\supp(Q_a)|\geq2\\
       \{Q_{a,j},P_j\}=0
    }}|h_a|\\
    \leq & \sum_{j\in\supp(P)}m_j(P_j)
\end{align*}
which is \eqref{eq:general-single-site-global-condition}.

\end{proof}

\paragraph*{Local depolarizing noise.}
For local depolarizing noise the positivity threshold takes a particularly simple form.

\begin{corollary}[Local depolarizing noise]
\label{cor:local-depolarizing-noise}
Consider the generator \eqref{eq:general-single-site-generator} with
\begin{equation}
    \cD_j^\star(R)=-\gamma_jR,
    \qquad \gamma_j\geq0,
    \quad R\in\{X,Y,Z\}.
\end{equation}
when $R$ is a single qubit Pauli on site $j$.
The Pauli-parity frame admits a CTMC generator if and only if
\begin{equation}
    \gamma_j\geq
    2\sum_{a:\{Q_{a,j},R\}=0}|h_a|
    \qquad\forall j\in[n],\ R\in\{X,Y,Z\}.
    \label{eq:depolarizing-local-exact-condition}
\end{equation}
\end{corollary}

\begin{proof}
The noise term is diagonal, and distinct single-site Hamiltonian
terms give distinct off-diagonal outputs, so
\[
    m_j(R)
    =\gamma_j
     -2\sum_{\substack{
        a:\supp(Q_a)=\{j\}\\
        \{Q_{a,j},R\}=0
     }}|h_a|.
\]
Substituting into
Eq.~\eqref{eq:general-single-site-condition} finishes the proof.
\end{proof}

\noindent The same threshold also governs the Schr\"odinger-picture representation (Appendix~\ref{app:schrodinger}), because depolarizing noise treats every Pauli direction symmetrically.

We now give two consequences for nonuniform local depolarizing noise.
Define
\begin{equation}
    \gamma_{\min}:=\min_{j\in[n]}\gamma_j.
\end{equation}

\begin{corollary}[Bounded-incidence Hamiltonians]
\label{cor:bounded-incidence-hamiltonians}
In the setting of Corollary~\ref{cor:local-depolarizing-noise}, let $h:=\max_a|h_a|$ and suppose each site belongs to at most
\begin{equation}
    \ell:=\max_{j\in[n]}|\{a:j\in\supp(Q_a)\}|
\end{equation}
Hamiltonian terms. Then the Pauli-parity frame admits a CTMC generator whenever
\begin{equation}
    \gamma_{\min}\geq2h\ell.
    \label{eq:bounded-incidence-threshold}
\end{equation}
\end{corollary}

\begin{proof}
For every $j$ and $R\in\{X,Y,Z\}$,
$\sum_{a:\{Q_{a,j},R\}=0}|h_a|
    \leq\sum_{a:j\in\supp(Q_a)}|h_a|
    \leq h\ell$.
Since $\gamma_j\geq\gamma_{\min}$, the assumption implies
Eq.~\eqref{eq:depolarizing-local-exact-condition}.
\end{proof}

\begin{corollary}[Power-law two-body Hamiltonians]
\label{cor:power-law-hamiltonians}
Let $\Lambda$ be a finite subset of a $D$-dimensional integer lattice
with an integer-valued metric $d$, and suppose there is a constant $C_D$
such that
\begin{equation}
    |\{j\in\Lambda:d(i,j)=r\}|
    \leq C_Dr^{D-1}
    \label{eq:lattice-shell-growth}
\end{equation}
for every $i\in\Lambda$ and integer $r\geq1$. Consider
\begin{equation}
    H=\sum_{i<j}\sum_{\sigma=1}^{K}
       J_{ij}^{(\sigma)}Q_{ij}^{(\sigma)},
    \qquad
    |J_{ij}^{(\sigma)}|\leq\frac{h}{d(i,j)^\alpha},
    \label{eq:power-law-pauli-hamiltonian}
\end{equation}
where $Q_{ij}^{(\sigma)}$ is supported on $\{i,j\}$, with local depolarizing noise as in Corollary~\ref{cor:local-depolarizing-noise}. If $\alpha>D$,
the Pauli-parity frame admits a CTMC generator whenever
\begin{equation}
    \gamma_{\min}
    \geq2C_DKh\,\zeta(\alpha-D+1),
    \label{eq:power-law-positivity-threshold}
\end{equation}
where $\zeta$ is the Riemann zeta function.
\end{corollary}

\begin{proof}For each site $i$ and $R\in\{X,Y,Z\}$, the sum of absolute
coefficients of collected Hamiltonian terms anticommuting with $R_i$
is at most
\begin{align}
    \sum_{a:\{Q_{a,i},R\}=0}|h_a|
    &\leq\sum_{j\neq i}\sum_{\sigma=1}^{K}|J_{ij}^{(\sigma)}|
       \nonumber\\
    &\leq Kh\sum_{j\neq i}\frac1{d(i,j)^\alpha}\nonumber\\
    &\leq C_DKh\sum_{r=1}^{\infty}r^{D-1-\alpha}\nonumber\\
    &=C_DKh\,\zeta(\alpha-D+1).
\end{align}
The series converges because $\alpha>D$. The claimed threshold
therefore implies the local condition in
Corollary~\ref{cor:local-depolarizing-noise}.
\end{proof}

\section{Numerical illustrations}
\label{sec:numerics-expander}
 
We illustrate properties of the parity-frame Monte Carlo algorithm on noisy transverse-field
Ising dynamics. We consider the model on both random regular graphs initialized in highly entangled graph states, and square lattices. The random regular graphs are a natural test bed as the
interaction graph is an expander, so tensor-network methods are expected to
struggle, while the square lattices are used to study the system size dependent growth of the Feynman--Kac weights in a uniform setting. We first study the dynamical response of a local observable and
the sampling overhead below the positivity threshold through the growth of the Feynman--Kac weights. We then show that, above
the threshold, the same framework simulates an evolution simultaneously exhibiting both
nonstabilizer magic and extensive distillable entanglement.
 
\subsection{Dynamical response and sampling below the positivity threshold}
\label{subsec:expander-response}
 
\paragraph{Model.}

Let $G=(V,E)$ be a graph on $n$ vertices each carrying a spin-$1/2$. We consider the transverse field Ising model defined over $G$:
\begin{equation}
    H_G=\sum_{\{i,j\}\in E}J_{ij}Z_iZ_j
    +h\sum_{i\in V}X_i,\label{eq:expander-H}
\end{equation}
where every site is subject to local depolarizing noise
\begin{equation}
    \mathcal L(\rho)=-i[H_G,\rho]
    +\sum_{i\in V}\mathcal D_i(\rho)
    \label{eq:expander-L}
\end{equation}
for $\mathcal{D}_i(R)=-\gamma_i R $ for all $R\in\{X_i,Y_i,Z_i\}$.
\paragraph{Positivity threshold.}
For this model, Corollary~\ref{cor:local-depolarizing-noise} gives the local
threshold
\begin{equation}
    \gamma_{c,i}
    =2\left(|h|+\sum_{j\in N(i)}|J_{ij}|\right).
    \label{eq:expander-gamma-c}
\end{equation}
We parameterize the noise as $\gamma_i=\alpha\,\gamma_{c,i}$. For
$\alpha\geq1$ the parity-frame generator is a genuine CTMC generator, while for
$\alpha<1$ one must use the signed Feynman--Kac estimator.

\paragraph{Random regular graphs initial state and observable.}

For the observable response experiment we take the graph $G$ to be a random $d$-regular graph with $d=3$, and sample $J_{ij}\sim\textrm{Unif}\,[-1,1]$. 
The system starts in the graph state
\begin{equation}
    |G\rangle=
    \prod_{\{i,j\}\in E}\mathrm{CZ}_{ij}
    |+\rangle^{\otimes n},
    \label{eq:expander-initial}
\end{equation}
which is stabilized by $K_i=X_i\prod_{j\in N(i)}Z_j$. Its Pauli expectation
values follow directly from the stabilizer group, so the terminal function
$g_{\rho_0}$ is cheap to evaluate and no state vector is stored
(Appendix~\ref{app:stabilizer-terminal}). This contrasts with
matrix-product-state methods: on an expander graph the Schmidt rank across a
balanced cut is exponential in $n$, so the required bond dimension is
exponentially large for any ordering of the spins~\cite{Hein_2004}.
 
For an oriented edge $i\to j$ we measure the response observable
\begin{equation}
    O_{ij}=Y_i\prod_{k\in N(i)\setminus\{j\}}Z_k .
    \label{eq:expander-response-observable}
\end{equation}
We choose this observable because it is initially orthogonal to the stabilizer group, so
$\langle O_{ij}(0)\rangle=0$, and the Ising coupling on the selected edge
generates a linear response at first order, since
$i[J_{ij}Z_iZ_j,O_{ij}]=2J_{ij}K_i$, and therefore
\begin{equation}
    \langle O_{ij}(t)\rangle=2J_{ij}t+O(t^2).
    \label{eq:expander-response-slope}
\end{equation}
This provides us with an analytical handle to benchmark the simulations at short times. 
\smallskip

\begin{figure*}[t]
    \centering
    \includegraphics[scale =.95]{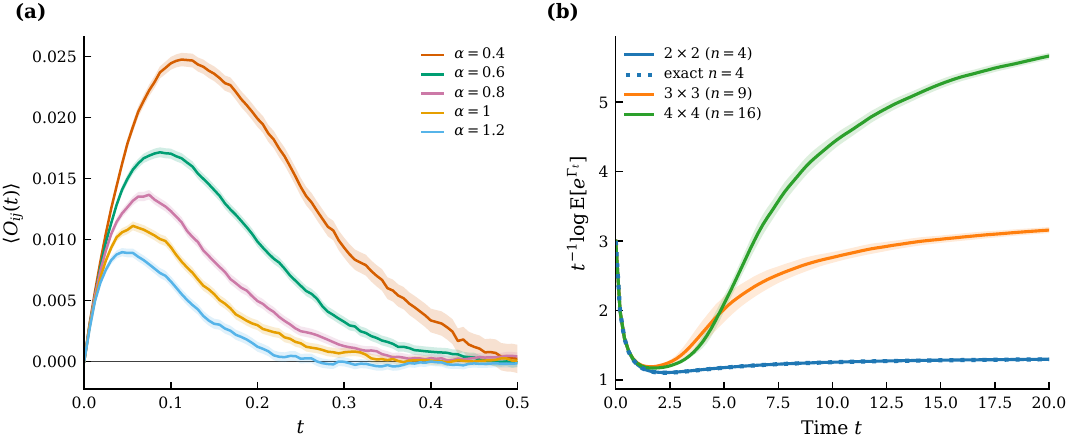}
    \caption{
    \textbf{Dynamical response on random regular graphs and Feynman--Kac weight growth
    on square lattices.}
    (a) For the Hamiltonian in Eq.~\eqref{eq:expander-H},
    with $d=3$, $h=1$, $J_{ij}\sim[-1,1]$ sampled uniformly for $(i,j)\in E$, and where the initial state is the
    corresponding graph state we plot the evolution of the response observable $O_{ij}$ for
    $n=10^4$ and noise strengths
    $\alpha\in\{0.4,0.6,0.8,1,1.2\}$.
    Shaded bands indicate Monte Carlo uncertainty, where $500000$ trajectories per time point were used. The average number of jumps in the Gillespie subroutine per trajectory was less than 7 for all $\alpha$ values.   
    (b) For the Ising model on a square lattice of varying size with $h$, $J_{ij}=1$ and $\alpha=0.5$, we plot the rescaled logarithm of the growth of the average Feynman--Kac weight $t^{-1}\log\mathbb{E}[e^{\Gamma_t}]$. The initial observable for all sizes is a single site $Y$ in the corner of the lattice.  For short times the system size dependence is not apparent, while at longer times the growth rate saturates to a system size dependent constant.
    }
    \label{fig:expander-response}
\end{figure*}

Figure~\ref{fig:expander-response}(a) shows $\langle O_{ij}(t)\rangle$ for
several noise strengths on a graph with $n=10^4$ vertices. The response first
grows and then relaxes towards zero, and stronger noise suppresses its
maximum; shaded bands indicate Monte Carlo uncertainty. This demonstrates that the method can still track noisy observable expectation values for very large system sizes to their equilibrium values with modest resources even when the noise value is below the positivity threshold. We provide a qualitative explanation as to why this is the case below. 

\paragraph{Below threshold Feynman--Kac growth. 
}

For the experiment tracking the growth of the Feynman--Kac weights we take $G$ to be a square lattice of sizes $n=4,9,16$, and $J_{ij}=1$ for all of the edges. We initialize the simulation in a single site $Y$ at the corner of each lattice, set $\alpha = 0.5$, and track the logarithm of the average Feynman--Kac weight normalized by $t$: $t^{-1}\log\mathbb{E}[e^{\Gamma_t}]$.

Figure~\ref{fig:expander-response}(b) shows that the growth rate of the Feynman--Kac factors is nearly unchanged across the three simulated sizes at short times. The curves are nearly identical over the interval $t\in(0,0.5)$, which from Figure~\ref{fig:expander-response}(a) is approximately the time needed to relax under the noisy dynamics even for very large system sizes. At longer times the growth rate stabilizes and converges to a rate set by the system size. All in all this suggests that the dynamics of noisy local observables can be simulated through to equilibrium without system size dependent overhead.
 
Here we give a heuristic argument for why this phenomenon is observed, noting that it is meant to be more qualitative than rigorous. 
Below threshold, each trajectory acquires the Feynman--Kac factor $e^{\Gamma_t}$, where
\begin{equation}
\Gamma_t=\int_0^t\Delta_{P_s}\,ds,
    \qquad
    \Delta_P=
    \left[L_{PP}+\sum_{R\neq P}|L_{PR}|\right]_+,
    \label{eq:expander-weight}
\end{equation}
where $P_s$ is the Pauli string visited by the auxiliary process at time $s$. At and above threshold $\Delta_P=0$ for every Pauli
string, so the weight is identically one. 
Let $\ell_s:=|P_s|$ be the weight of the Pauli string visited by the auxiliary
process at time $s$, i.e.\ the number of sites on which it acts
nontrivially.\footnote{The weight $\ell$ is the quantity that enters
$\Delta_P$. Because the dynamics can also return sites inside a string to the
identity, $\ell_s$ is smaller than the size of the region the string has spread
over. Well inside that region, however, the auxiliary process relaxes to a
uniformly random string, in which each site is nontrivial with probability
$3/4$. Up to boundary corrections, $\ell_s$ is therefore proportional to the
volume of that region, and the growth laws derived below for the region carry
over to $\ell_s$.}
Both contributions to $\Delta_P$ are
controlled by $\ell$. The depolarizing term is diagonal and acts only on the
support of $P$, so $L_{PP}=-\sum_{i\in\operatorname{supp}P}\gamma_i$. The contribution to the 
off-diagonal elements $|L_{PR}|$ comes solely from the Hamiltonian part $H_G$. The latter anticommutes with $P$ on at least
one site $i\in\operatorname{supp}P$, and the terms that anticommute with $P$ on
a given site $i$ have total rate at most $\gamma_{c,i}$, \eqref{eq:expander-gamma-c}. Hence
$\sum_{R\neq P}|L_{PR}|\le\sum_{i\in\operatorname{supp}P}\gamma_{c,i}$, and with
$\gamma_i=\alpha\gamma_{c,i}$,
\begin{equation}
    0\le\Delta_P\le(1-\alpha)\sum_{i\in\operatorname{supp}P}\gamma_{c,i}
    \le(1-\alpha)\,\gamma_c^{\max}\,\ell,
    \label{eq:delta-bound}
\end{equation}
where $\gamma_c^{\max}:=\max_i\gamma_{c,i}\le2(|h|+dJ)$ and $d$ is the maximum degree of the interaction graph and $J:=\max_{\{i,j\}\in E}|J_{ij}|$. Note that this bound represents an atypical worst case scenario where every site carries the Pauli
operator that anticommutes with the largest possible set of terms. For typical
strings at short times, Pauli operators are likely to be concentrated on a small number of sites, and we expect the prefactor in front of $\ell$ in the expression of $\Delta_P$ to be smaller. This is reflected in our simulations where we see good convergence for average observables even well below the critical value $\alpha=1$, see Fig.~\ref{fig:expander-response}. 

We thus see that the logarithm of the weight accumulated along a
trajectory, $\Gamma_t$, is controlled by the time integral of the string
length, $\Gamma_t\propto\int_0^t\ell_s\,ds$ and now analyze its time-evolution. First, remark that the growth of $\ell_s$ does not depend on the noise. The auxiliary string jumps
from $P$ to $R$ at rate $|L_{PR}|$, which does not involve $\gamma_i$. The
statistics of $\ell_s$ are therefore the same for every noise strength,
including the noiseless case. Remark also that since the initial observable is localized somewhere in the graph, the short-time growth is agnostic about the graph size $n$. At late times, since the jump rates are symmetric,
$|L_{PR}|=|L_{RP}|$, the uniform distribution over Pauli strings is
stationary. On a finite graph the string eventually becomes a uniformly random
string, and its length saturates at $\ell_\infty=3n/4$, with fluctuations of
order $\sqrt n$.

Before saturation, the growth of $\ell_s$ is set by the geometry of the
interaction graph. The string can only grow at the boundary $\partial S_s$ of
the region $S_s$ it has spread over, and there it experiences an entropic
outward drift: there are $\binom n\ell3^\ell$ strings of weight $\ell$, so near
the boundary there are more ways to extend the string than to shrink it.
Schematically,
\begin{equation}
    \frac{\mathrm d\ell_s}{\mathrm ds}\;\propto\;|\partial S_s|\times v,
    \label{eq:growth-law}
\end{equation}
where $v>0$ is the drift velocity of the boundary. We take $v$ constant; in
general it depends on the disorder realisation.

On a square lattice, a typical connected region $S$ will have a boundary on the order of $\sqrt{|S|}$. Moreover, we typically have $\ell_s\approx |S_s|$. Plugging this into \eqref{eq:growth-law} yields $\ell_t \approx (\frac{v}{2}t + \sqrt{\ell _0})^2$ while integrating yields that $\Gamma_t\propto t^3$ asymptotically. This holds until the string has spread over the whole system, i.e.\ until
$\ell_s$ reaches its saturation value $3n/4$.

\subsection{Magic and entanglement above the positivity threshold}
\label{subsec:expander-resources}
 
We now ask whether the positive-rate regime can still describe states with
genuinely nonclassical resources. Starting from the same graph state
$|G\rangle$, we add a single Ising coupling between two vertices $a,b$ that
are far apart in the original graph,
\begin{equation}
    H_{\mathrm{res}}=H_G+gZ_aZ_b,
    \qquad d_G(a,b)\geq 3 .
    \label{eq:expander-resources-H}
\end{equation}
The depolarizing rates are chosen above the correspondingly updated threshold,
\begin{equation}
    \gamma_i\geq\gamma^{\mathrm{res}}_{c,i}
    =\gamma_{c,i}+2|g|(\delta_{ia}+\delta_{ib}),
    \label{eq:expander-resources-threshold}
\end{equation}
so that the parity-frame dynamics remains a genuine continuous-time Markov
chain.
 
\paragraph{Magic witness.}
Define
\begin{equation}
    T_a=Y_aZ_b\prod_{j\in N(a)}Z_j,
    \qquad
    T_b=Z_aY_b\prod_{j\in N(b)}Z_j,
\end{equation}
and the five-term observable
\begin{equation}
    W_{ab}=K_a+K_b-K_aK_b+T_a+T_b,
    \label{eq:expander-resources-magic-witness}
\end{equation}
where we recall the definition of the stabilizer $K_i=X_i\prod_{j\in N(i)}Z_j$. Every convex mixture of stabilizer states $\sigma$ satisfies
$\Tr[W_{ab}\sigma]\leq 1$. A positive value of
$\langle W_{ab}(t)\rangle-1$ therefore certifies that $\rho_t$ lies outside
the stabilizer polytope, and it also lower-bounds the trace distance to that
polytope (Appendix~\ref{app:expander-resources}). The initial graph state
saturates the bound, and the extra coupling drives it upward at a rate set
by $g$:
\begin{equation}
    \langle W_{ab}(0)\rangle=1,
    \qquad
    \left.\frac{d}{dt}\langle W_{ab}(t)\rangle\right|_{t=0}=4g .
    \label{eq:expander-resources-magic-slope}
\end{equation}
Both the stabilizer inequality and the short-time response are derived in
Appendix~\ref{app:expander-resources}.
 
\paragraph{Entanglement certificate.}
We quantify entanglement across a balanced bipartition $V=A\sqcup B$ using the
average graph stabilizer,
\begin{equation}
    \overline K=\frac1n\sum_{i\in V}K_i,
    \qquad k(t)=\Tr[\overline K\rho_t].
    \label{eq:expander-resources-Kbar}
\end{equation}
Let $r=\operatorname{rank}_{\mathbb F_2}\Omega_{AB}$ be the binary rank of the
adjacency matrix associated to $G$ across the cut, and let
$h_2(p)=-p\log_2p-(1-p)\log_2(1-p)$ be the binary entropy. The measured
expectation value bounds the one-way distillable entanglement \cite{Devetak_2005},
\begin{equation}
    \frac{D_{\rightarrow}(A:B)_{\rho_t}}{n}
    \geq d_{\mathrm{cert}}(t)
    :=\left[\frac rn-h_2\!\left(\frac{1-k(t)}2\right)\right]_+ ,
    \label{eq:expander-resources-distillable}
\end{equation}
with $[x]_+=\max\{x,0\}$. Equivalently, if $p_\star\in[0,1/2]$ solves
$h_2(p_\star)=r/n$, then $k(t)>k_{\mathrm{crit}}:=1-2p_\star$ certifies
entanglement across $A:B$. The two observables $W_{ab}$ and $\overline K$
have Pauli one-norms $5$ and $1$, respectively, so both are estimated directly
by the positive-rate algorithm. The entropy bound is derived in
Appendix~\ref{app:expander-resources}. 
 
\begin{figure}[t]
    \centering
    \includegraphics[scale = 0.875]{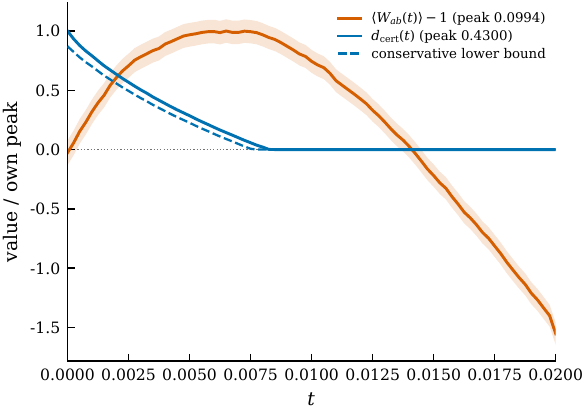}
    \caption{\textbf{Nonstabilizer magic and distillable entanglement in the
    positive-rate regime.} A $d=3$ random regular graph with $n=200$
    is prepared in its graph state and evolved under
    $H_{\mathrm{res}}=H_G+10Z_0Z_1$, where $d_G(0,1)=4$ and
    $\gamma_i=1.1\gamma^{\mathrm{res}}_{c,i}$.
     We plot the magic violation and entanglement certificate,
    each normalized by its own peak value, highlighting their overlap.}
    \label{fig:expander-resources}
    \label{fig:expander-magic}
\end{figure}

\paragraph{Results.}
Figure~\ref{fig:expander-resources} shows both diagnostics for $n=200$, $d=3$,
$g=10$ and $\gamma_i=1.1\,\gamma^{\mathrm{res}}_{c,i}$, with the selected
vertices $(a,b)=(0,1)$ at distance $d_G(a,b)=4$. For the chosen balanced cut,
$r=86$, giving an initial certified entanglement density $r/n=0.43$ ebits per
qubit and a critical value $k_{\mathrm{crit}}=0.8239$. The magic witness peaks
at $\langle W_{ab}\rangle-1=0.0994$ at $t=0.0065$, and over an initial time
window its violation coexists with a positive lower bound on distillable
entanglement. The positive-rate classical stochastic representation therefore
captures the evolution of a mixed state that exhibits both nonstabilizer magic
and extensive entanglement.
 
\section{Stochastic simulation of many-body metrology}
\label{sec:metrology}

Quantum metrology can be used to estimate unknown parameters in a Hamiltonian, such as the strength of a weak field, by letting the system evolve and measuring an observable whose expectation value depends on the parameter. Determining how the uncertainty scales with system size can require solving the interacting dynamics, which becomes computationally demanding as the number of qubits grows. Noise can degrade the precision enabled by quantum correlations, while our stochastic simulation method requires sufficient noise. Here we show that both conditions can be simultaneously met. More precisely, we prove that the uncertainty achieves local Heisenberg scaling in an interacting many-body system under noise that permits efficient stochastic simulation, and we use our method to estimate the uncertainty for systems of up to 10,000 qubits.

\begin{figure*}[t]
	\centering
	\includegraphics[width=0.96\textwidth]{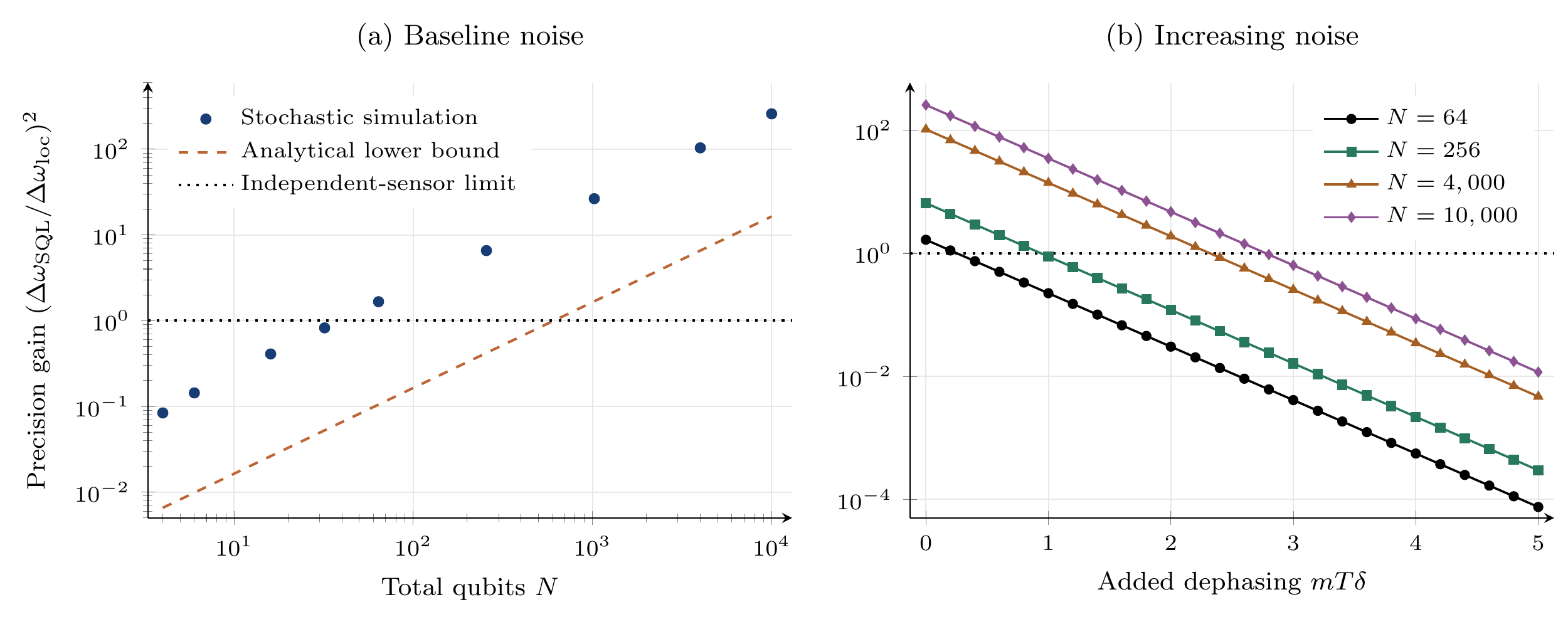}
	\caption{Local precision compared with ideal independent sensors.
		Both panels show the squared uncertainty ratio
		$(\Delta\omega_{\rm SQL}/\Delta\omega_{\rm loc})^2$.
		A value of one (dotted line) means equal precision; a gain above one
		means lower uncertainty, and a gain of $100$ means ten times smaller
		uncertainty. (a) Gain versus system size at baseline noise.
		The dashed line is the analytical lower bound from
		Appendix~\ref{app:interacting-metrology}.
		(b) For four system sizes, increasing the dephasing rate on $A$ lowers
		the gain. The horizontal axis shows $mT\delta$, the added dephasing rate
		multiplied by the number of qubits in $A$ and the sensing time;
		zero denotes baseline noise. Stochastic sampling uncertainty is
		quantified by approximate 95\% confidence intervals, too small to
		distinguish from the markers at this scale.
		Points along each noise curve share simulated paths.}
	\label{fig:ibm-gains}
\end{figure*}

In this Section, the central quantity which needs to be computed is the mean measurement outcome
\[
\mu(\omega)=\Tr\!\left[P\,e^{T\mathcal L_\omega}(\rho_0)\right],
\]
and its derivative at zero, $\mu'(0)$.
Here $\rho_0$ is the initial probe state, $e^{T\mathcal L_\omega}(\rho_0)$
is its state after evolving for time $T$ at the unknown frequency
$\omega$, and $P$ is the observable measured at the end. The trace
gives the mean measurement outcome.

We use two registers $A,B$ of $m$ qubits each, prepared in the state
\begin{equation}
	\ket{\psi_0}
	= \frac{\ket{0^m}_A+i\ket{1^m}_A}{\sqrt{2}}\otimes\ket{0^m}_B,
	\qquad N=2m .
	\label{eq:interacting-metrology-probe}
\end{equation}
The initial density matrix is $\rho_0=\ketbra{\psi_0}{\psi_0}$,
and both registers count toward the total $N$. The generator
$\mathcal L_\omega$ combines single-site Pauli noise with the
Hamiltonian $H_\omega=H_0+\omega S_z$ [Eq.~\eqref{eq:ibm-generator}].
The unknown frequency multiplies
$S_z=\tfrac12\sum_j(Z_{A_j}+Z_{B_j})$ and is measured relative to the
known reference frequency. We assume that the signal term $\omega S_z$
is weak and aim to estimate $\omega$ near $\omega=0$
(our reference value for local estimation).
During the same evolution, the known $H_0$ couples each qubit in $A$
to its partner in $B$ and drives a transverse-field Ising model on
a connected graph in $B$ [Eq.~\eqref{eq:ibm-hamiltonian}].
We choose the measured observable $P=\prod_{j=1}^m X_{A_j}$.

The local noise consists of independent Pauli flips:
\begin{equation}
	\begin{aligned}
		\mathcal L_\omega(\rho)={}&-i[H_\omega,\rho]
		+\frac12\sum_{j=1}^{m}\bigl[
		\Gamma\,\mathcal D_{X_{A_j}}(\rho)
		+\lambda\,\mathcal D_{Z_{A_j}}(\rho)\bigr]
		\\
		&+\frac12\sum_{j=1}^{m}\bigl[
		r_j^X\,\mathcal D_{X_{B_j}}(\rho)
		+r_j^Z\,\mathcal D_{Z_{B_j}}(\rho)\bigr],
	\end{aligned}
	\label{eq:metrology-local-noise}
\end{equation}
where $\mathcal D_Q(\rho)=Q\rho Q-\rho$, and $X_{A_j},Z_{A_j}$
are single-qubit Pauli operators, with analogous notation on $B$.
All rates are nonnegative: $\Gamma$ and $\lambda$ describe transverse
flips and dephasing on $A$, while $r_j^X,r_j^Z$ describe noise on $B$.
We write $\lambda=c/(mT)+\delta$, where $c>0$ is a fixed dimensionless
constant and $\delta\geq0$ can be arbitrarily
large and independent of system size while preserving positivity of
our stochastic mapping. We call $\delta=0$ baseline noise since,
as discussed below, our analytical bound certifies local Heisenberg
scaling for these settings, with the remaining rates fixed as specified
in Appendix~\ref{app:interacting-metrology}.
That appendix gives the detailed conditions for efficient stochastic
simulation and the analytical sensitivity bounds.

For $N_{\rm exp}$
independent repetitions, the local error-propagation sensitivity
 at the reference frequency $\omega=0$, is~\cite{Toth2014Review}
\begin{equation}
	\Delta\omega_{\rm loc}
	=\frac{\sqrt{1-\mu(0)^2}}{|\mu'(0)|\sqrt{N_{\rm exp}}}.
	\label{eq:interacting-metrology-sensitivity}
\end{equation}
This is a central quantity of interest in quantum metrology, which we
evaluate numerically here. The numerator is the standard deviation of a measurement of $P$.
The slope $|\mu'(0)|$ tells us how strongly the mean changes with
frequency.

Within a strict subset of the regime efficiently simulable via our method, we can
determine analytically how the sensitivity in
Eq.~\eqref{eq:interacting-metrology-sensitivity} scales with system size.
The bounds proved in Appendix~\ref{app:interacting-metrology}
[Eq.~\eqref{eq:ibm-heisenberg}] establish, for the baseline noise
settings with $\delta=0$,
local Heisenberg scaling,
$\Delta\omega_{\rm loc}=\Theta(1/(NT\sqrt{N_{\rm exp}}))$,
at fixed interrogation time $T$. These bounds provide an independent
check on the numerical simulations, but do not determine the numerical
prefactor of the sensitivity. Moreover, for fixed added dephasing
$\delta>0$ independent of system size, our analytical bounds do not
determine the scaling with $N$. We compute the actual response
by stochastic simulation of the interacting dynamics,
for which we have no closed-form response solution.

Appendix~\ref{app:interacting-metrology} gives local noise conditions
that make the parity-frame generator positive.
The same appendix describes a method to compute the local error-propagation
sensitivity in Eq.~\eqref{eq:interacting-metrology-sensitivity} using our
parity-frame Monte Carlo algorithm. Pauli expectation
values in the initial stabilizer state are efficiently computable, so
the terminal function can be evaluated efficiently. The bounded-degree
interactions give polynomial access to the jump rates.
At the baseline the normalized slope has a positive lower bound
independent of $N$, so estimating it to fixed relative accuracy
also has polynomial cost.

Taking the prepared probe and ideal local measurements as resources
and counting only sensing time, we compare with the ideal independent-sensor
standard quantum limit (SQL), defined as
$\Delta\omega_{\rm SQL}=1/(T\sqrt{NN_{\rm exp}})$, at the same
$N$, $T$, and $N_{\rm exp}$. At baseline noise, the simulated squared uncertainty ratio
$(\Delta\omega_{\rm SQL}/\Delta\omega_{\rm loc})^2$ is
about $104$ at $N=4000$ and $258$ at $N=10000$. Increasing the
dephasing rate on $A$ by $\delta$ can erase that gain while preserving
the positive stochastic representation (Fig.~\ref{fig:ibm-gains}).

\section{Discussion}\label{sec:discussion}

We have phrased our results in the Heisenberg picture, but the framework works just as well in the Schr\"odinger picture. Swapping the definitions in Eq.~\eqref{eq:A-and-gB} gives
\[
  \rho_0 = \sum_x \lambda^{\rho_0}_x F_x, \qquad g_{O}(y) := \Tr[OF_y],
\]
so that we propagate a frame element of the initial state and evaluate the terminal element against the observable (see Appendix~\ref{app:schrodinger}). The trouble in the parity frame is evaluating $g_O$ for Pauli-sparse observables. For a Pauli string $R$ we have $g_R(F_{s,P}) = s\,2^{n-1}\delta_{RP}$, which is exponentially large and makes the estimator inefficient. 

The restriction to unital generators is due to the choice of frame rather than the method. In any equal-trace frame the row sums are $\sum_y M_{xy} = f^{-1}\Tr[F_x\,\cL(\mathbb{I})]$, and gauge transformations cannot change them (Section~\ref{sec:gauge-transform}). A Feynman--Kac potential therefore survives whenever $\cL(\mathbb{I})\neq 0$. One way around this, related to quantum detailed balance~\cite{Kossakowski1977}, would be to build a frame with $\Tr[\sigma F_x] = f$ for all $x$, for some state $\sigma$. Taking the $\sigma$-weighted trace of Eq.~\eqref{eq:transfer-matrix} would then give
\[
  m(x) = \sum_y M_{xy} = f^{-1}\Tr[F_x\,\cL(\sigma)],
\]
which vanishes for any Lindbladian with $\sigma$ as a fixed point. The parity frame is the case $\sigma = \mathbb{I}/2^n$. We do not know whether useful frames of this kind exist for other $\sigma$, or whether they admit a positivity criterion as clean as Theorem~\ref{thm:exact-parity-criterion}. Furthermore frames adapted to fermionic, bosonic or strongly correlated systems might also lower the noise threshold.

Another extension is to time-dependent Lindbladians, which should be possible using time-inhomogeneous versions of Gillespie's algorithm such as~\cite{Anderson2007}. If thresholds like ours exist in that setting, they would give noise levels above which the observable-estimation tasks considered here admit efficient classical simulation in a much more general setting.

Finally, our guarantees only apply at and above threshold, even though the numerics and an informal argument in Section~\ref{subsec:expander-response} show that local observables can still be tracked below it for very large system sizes. For future work it would be interesting to investigate the system size dependence of the below threshold sampling overhead further, making the arguments in the section rigorous. In particular, it is unclear whether a similar bound on $e^{\Gamma_t}$ survives in the thermodynamic limit for all geometries or whether the best bound on the accumulated weight diverges in finite time. Furthermore, for longer times, it would be interesting to investigate the rare-event and population-dynamics Monte Carlo methods developed for classical branching and interacting particle systems in order to help mitigate the sign problem where it cannot be removed.

\section{Conclusion}\label{sec:conclusion}

We have extended the frame formalism for simulating noisy quantum circuits from discrete gate sequences to arbitrary continuous-time generators. The resulting Feynman--Kac representation (Theorem~\ref{thm:signed-ctmc}) is exact and requires no Trotterization. The general sample-complexity bound contains the factor \(e^{2tV_{\max}}\), where \(V_{\max}\) depends on the frame and gauge. In the parity frame of signed Pauli strings, the sign problem can be removed if and only if a diagonal-dominance condition on the Pauli transfer matrix holds (Theorem~\ref{thm:exact-parity-criterion}). For local depolarizing noise this gives explicit thresholds on any interaction graph and in any dimension (Theorem~\ref{thm:exact-local-threshold}, Corollaries~\ref{cor:local-depolarizing-noise}--\ref{cor:power-law-hamiltonians}). Above them, Gillespie sampling gives an unbiased estimator of local observables with polynomial sample and runtime bounds (Proposition~\ref{prop:general-complexity}).

In numerics on random regular graphs, the method tracked local observables on up to $10^4$ qubits, including below threshold. Above threshold it simulated states with both nonstabilizer magic and extensive entanglement. We also applied our method to noisy quantum metrology, showing that quantum advantage in metrological applications can still be obtained in the noise regimes where our result is efficient. To our knowledge this is the first continuous-time algorithm that estimates local observables under many-body Lindbladian dynamics by sampling Pauli strings, with no Trotterization and no truncation of the operator expansion. Its cost depends on the noise strength rather than the entanglement, so it complements tensor-network methods. The open problems in Section~\ref{sec:discussion} are non-unital and time-dependent generators, other frames, and rigorous guarantees below threshold.

\paragraph*{Use of artificial intelligence.} Generative AI tools were used during the preparation of this manuscript to assist with drafting and editing, literature searches, technical discussions, checking and producing mathematical derivations, and developing numerical simulation code. The authors take full responsibility for the scientific content, correctness of the results, and final presentation of the manuscript.

\paragraph*{Acknowledgements.} TJ acknowledges support from the ANR-25-CE57-2088 JCJC (QuDi). SS, DSF and MPW were supported by the QuantERA II Programme that has received funding from the EU’s H2020 research and innovation programme under grant agreement number 101017733. DSF acknowledges financial support from the Novo Nordisk Foundation (Grant No. NNF20OC0059939 Quantum for Life) and by the ERC grant GIFNEQ 101163938. OF acknowledges support by the ERC grant AlgoQIP 851716 and by a government grant managed by the Agence Nationale de la Recherche under the Plan France 2030 with the reference ANR-22-PETQ-0007.

\bibliographystyle{apsrev4-2}
\bibliography{references}

\begin{thebibliography}{45}%
\makeatletter
\providecommand \@ifxundefined [1]{%
 \@ifx{#1\undefined}
}%
\providecommand \@ifnum [1]{%
 \ifnum #1\expandafter \@firstoftwo
 \else \expandafter \@secondoftwo
 \fi
}%
\providecommand \@ifx [1]{%
 \ifx #1\expandafter \@firstoftwo
 \else \expandafter \@secondoftwo
 \fi
}%
\providecommand \natexlab [1]{#1}%
\providecommand \enquote  [1]{``#1''}%
\providecommand \bibnamefont  [1]{#1}%
\providecommand \bibfnamefont [1]{#1}%
\providecommand \citenamefont [1]{#1}%
\providecommand \href@noop [0]{\@secondoftwo}%
\providecommand \href [0]{\begingroup \@sanitize@url \@href}%
\providecommand \@href[1]{\@@startlink{#1}\@@href}%
\providecommand \@@href[1]{\endgroup#1\@@endlink}%
\providecommand \@sanitize@url [0]{\catcode `\\12\catcode `\$12\catcode `\&12\catcode `\#12\catcode `\^12\catcode `\_12\catcode `\%12\relax}%
\providecommand \@@startlink[1]{}%
\providecommand \@@endlink[0]{}%
\providecommand \url  [0]{\begingroup\@sanitize@url \@url }%
\providecommand \@url [1]{\endgroup\@href {#1}{\urlprefix }}%
\providecommand \urlprefix  [0]{URL }%
\providecommand \Eprint [0]{\href }%
\providecommand \doibase [0]{https://doi.org/}%
\providecommand \selectlanguage [0]{\@gobble}%
\providecommand \bibinfo  [0]{\@secondoftwo}%
\providecommand \bibfield  [0]{\@secondoftwo}%
\providecommand \translation [1]{[#1]}%
\providecommand \BibitemOpen [0]{}%
\providecommand \bibitemStop [0]{}%
\providecommand \bibitemNoStop [0]{.\EOS\space}%
\providecommand \EOS [0]{\spacefactor3000\relax}%
\providecommand \BibitemShut  [1]{\csname bibitem#1\endcsname}%
\let\auto@bib@innerbib\@empty
\bibitem [{\citenamefont {Metropolis}\ \emph {et~al.}(1953)\citenamefont {Metropolis}, \citenamefont {Rosenbluth}, \citenamefont {Rosenbluth}, \citenamefont {Teller},\ and\ \citenamefont {Teller}}]{Metropolis1953}%
  \BibitemOpen
  \bibfield  {author} {\bibinfo {author} {\bibfnamefont {N.}~\bibnamefont {Metropolis}}, \bibinfo {author} {\bibfnamefont {A.~W.}\ \bibnamefont {Rosenbluth}}, \bibinfo {author} {\bibfnamefont {M.~N.}\ \bibnamefont {Rosenbluth}}, \bibinfo {author} {\bibfnamefont {A.~H.}\ \bibnamefont {Teller}},\ and\ \bibinfo {author} {\bibfnamefont {E.}~\bibnamefont {Teller}},\ }\href {https://doi.org/10.1063/1.1699114} {\bibfield  {journal} {\bibinfo  {journal} {J. Chem. Phys.}\ }\textbf {\bibinfo {volume} {21}},\ \bibinfo {pages} {1087} (\bibinfo {year} {1953})}\BibitemShut {NoStop}%
\bibitem [{\citenamefont {Gillespie}(1977)}]{Gillespie1977}%
  \BibitemOpen
  \bibfield  {author} {\bibinfo {author} {\bibfnamefont {D.~T.}\ \bibnamefont {Gillespie}},\ }\href {https://doi.org/10.1021/j100540a008} {\bibfield  {journal} {\bibinfo  {journal} {J. Phys. Chem.}\ }\textbf {\bibinfo {volume} {81}},\ \bibinfo {pages} {2340} (\bibinfo {year} {1977})}\BibitemShut {NoStop}%
\bibitem [{\citenamefont {Feynman}(1982)}]{Feynman1982}%
  \BibitemOpen
  \bibfield  {author} {\bibinfo {author} {\bibfnamefont {R.~P.}\ \bibnamefont {Feynman}},\ }\href {https://doi.org/10.1007/BF02650179} {\bibfield  {journal} {\bibinfo  {journal} {Int. J. Theor. Phys.}\ }\textbf {\bibinfo {volume} {21}},\ \bibinfo {pages} {467} (\bibinfo {year} {1982})}\BibitemShut {NoStop}%
\bibitem [{\citenamefont {{Arute, F. et al.}}(2019)}]{Arute2019}%
  \BibitemOpen
  \bibfield  {author} {\bibinfo {author} {\bibnamefont {{Arute, F. et al.}}},\ }\href {https://doi.org/10.1038/s41586-019-1666-5} {\bibfield  {journal} {\bibinfo  {journal} {Nature}\ }\textbf {\bibinfo {volume} {574}},\ \bibinfo {pages} {505} (\bibinfo {year} {2019})}\BibitemShut {NoStop}%
\bibitem [{\citenamefont {Pan}\ \emph {et~al.}(2022)\citenamefont {Pan}, \citenamefont {Chen},\ and\ \citenamefont {Zhang}}]{PanChenZhang2022}%
  \BibitemOpen
  \bibfield  {author} {\bibinfo {author} {\bibfnamefont {F.}~\bibnamefont {Pan}}, \bibinfo {author} {\bibfnamefont {K.}~\bibnamefont {Chen}},\ and\ \bibinfo {author} {\bibfnamefont {P.}~\bibnamefont {Zhang}},\ }\href {https://doi.org/10.1103/PhysRevLett.129.090502} {\bibfield  {journal} {\bibinfo  {journal} {Phys. Rev. Lett.}\ }\textbf {\bibinfo {volume} {129}},\ \bibinfo {pages} {090502} (\bibinfo {year} {2022})}\BibitemShut {NoStop}%
\bibitem [{\citenamefont {{Kim, Y. et al.}}(2023)}]{Kim2023}%
  \BibitemOpen
  \bibfield  {author} {\bibinfo {author} {\bibnamefont {{Kim, Y. et al.}}},\ }\href {https://doi.org/10.1038/s41586-023-06096-3} {\bibfield  {journal} {\bibinfo  {journal} {Nature}\ }\textbf {\bibinfo {volume} {618}},\ \bibinfo {pages} {500} (\bibinfo {year} {2023})}\BibitemShut {NoStop}%
\bibitem [{\citenamefont {Tindall}\ \emph {et~al.}(2024)\citenamefont {Tindall}, \citenamefont {Fishman}, \citenamefont {Stoudenmire},\ and\ \citenamefont {Sels}}]{Tindall2024PRXQ}%
  \BibitemOpen
  \bibfield  {author} {\bibinfo {author} {\bibfnamefont {J.}~\bibnamefont {Tindall}}, \bibinfo {author} {\bibfnamefont {M.}~\bibnamefont {Fishman}}, \bibinfo {author} {\bibfnamefont {E.~M.}\ \bibnamefont {Stoudenmire}},\ and\ \bibinfo {author} {\bibfnamefont {D.}~\bibnamefont {Sels}},\ }\href {https://doi.org/10.1103/PRXQuantum.5.010308} {\bibfield  {journal} {\bibinfo  {journal} {PRX Quantum}\ }\textbf {\bibinfo {volume} {5}},\ \bibinfo {pages} {010308} (\bibinfo {year} {2024})}\BibitemShut {NoStop}%
\bibitem [{\citenamefont {Begu\v{s}i\'c}\ \emph {et~al.}(2024)\citenamefont {Begu\v{s}i\'c}, \citenamefont {Gray},\ and\ \citenamefont {Chan}}]{Begusic2024}%
  \BibitemOpen
  \bibfield  {author} {\bibinfo {author} {\bibfnamefont {T.}~\bibnamefont {Begu\v{s}i\'c}}, \bibinfo {author} {\bibfnamefont {J.}~\bibnamefont {Gray}},\ and\ \bibinfo {author} {\bibfnamefont {G.~K.-L.}\ \bibnamefont {Chan}},\ }\href {https://doi.org/10.1126/sciadv.adk4321} {\bibfield  {journal} {\bibinfo  {journal} {Sci. Adv.}\ }\textbf {\bibinfo {volume} {10}},\ \bibinfo {pages} {eadk4321} (\bibinfo {year} {2024})}\BibitemShut {NoStop}%
\bibitem [{\citenamefont {{King, A. D. et al.}}(2025)}]{King2025}%
  \BibitemOpen
  \bibfield  {author} {\bibinfo {author} {\bibnamefont {{King, A. D. et al.}}},\ }\href {https://doi.org/10.1126/science.ado6285} {\bibfield  {journal} {\bibinfo  {journal} {Science}\ }\textbf {\bibinfo {volume} {388}},\ \bibinfo {pages} {199} (\bibinfo {year} {2025})}\BibitemShut {NoStop}%
\bibitem [{\citenamefont {Tindall}\ \emph {et~al.}(2025)\citenamefont {Tindall}, \citenamefont {Mello}, \citenamefont {Fishman}, \citenamefont {Stoudenmire},\ and\ \citenamefont {Sels}}]{Tindall2025}%
  \BibitemOpen
  \bibfield  {author} {\bibinfo {author} {\bibfnamefont {J.}~\bibnamefont {Tindall}}, \bibinfo {author} {\bibfnamefont {A.}~\bibnamefont {Mello}}, \bibinfo {author} {\bibfnamefont {M.}~\bibnamefont {Fishman}}, \bibinfo {author} {\bibfnamefont {M.}~\bibnamefont {Stoudenmire}},\ and\ \bibinfo {author} {\bibfnamefont {D.}~\bibnamefont {Sels}},\ }\href {https://arxiv.org/abs/2503.05693} {\bibinfo {title} {Dynamics of disordered quantum systems with two- and three-dimensional tensor networks}} (\bibinfo {year} {2025}),\ \Eprint {https://arxiv.org/abs/2503.05693} {arXiv:2503.05693 [quant-ph]} \BibitemShut {NoStop}%
\bibitem [{\citenamefont {{Morvan, A. et al.}}(2024)}]{Morvan2024}%
  \BibitemOpen
  \bibfield  {author} {\bibinfo {author} {\bibnamefont {{Morvan, A. et al.}}},\ }\href {https://doi.org/10.1038/s41586-024-07998-6} {\bibfield  {journal} {\bibinfo  {journal} {Nature}\ }\textbf {\bibinfo {volume} {634}},\ \bibinfo {pages} {328} (\bibinfo {year} {2024})}\BibitemShut {NoStop}%
\bibitem [{\citenamefont {Blankenbecler}\ \emph {et~al.}(1981)\citenamefont {Blankenbecler}, \citenamefont {Scalapino},\ and\ \citenamefont {Sugar}}]{Blankenbecler1981}%
  \BibitemOpen
  \bibfield  {author} {\bibinfo {author} {\bibfnamefont {R.}~\bibnamefont {Blankenbecler}}, \bibinfo {author} {\bibfnamefont {D.~J.}\ \bibnamefont {Scalapino}},\ and\ \bibinfo {author} {\bibfnamefont {R.~L.}\ \bibnamefont {Sugar}},\ }\href {https://doi.org/10.1103/PhysRevD.24.2278} {\bibfield  {journal} {\bibinfo  {journal} {Phys. Rev. D}\ }\textbf {\bibinfo {volume} {24}},\ \bibinfo {pages} {2278} (\bibinfo {year} {1981})}\BibitemShut {NoStop}%
\bibitem [{\citenamefont {Sandvik}(2010)}]{Sandvik2010}%
  \BibitemOpen
  \bibfield  {author} {\bibinfo {author} {\bibfnamefont {A.~W.}\ \bibnamefont {Sandvik}},\ }in\ \href {https://doi.org/10.1063/1.3518900} {\emph {\bibinfo {booktitle} {AIP Conference Proceedings}}},\ Vol.\ \bibinfo {volume} {1297}\ (\bibinfo {year} {2010})\ pp.\ \bibinfo {pages} {135--338}\BibitemShut {NoStop}%
\bibitem [{\citenamefont {Prokof'ev}\ \emph {et~al.}(1998)\citenamefont {Prokof'ev}, \citenamefont {Svistunov},\ and\ \citenamefont {Tupitsyn}}]{Prokofev1998}%
  \BibitemOpen
  \bibfield  {author} {\bibinfo {author} {\bibfnamefont {N.~V.}\ \bibnamefont {Prokof'ev}}, \bibinfo {author} {\bibfnamefont {B.~V.}\ \bibnamefont {Svistunov}},\ and\ \bibinfo {author} {\bibfnamefont {I.~S.}\ \bibnamefont {Tupitsyn}},\ }\href {https://doi.org/10.1134/1.558661} {\bibfield  {journal} {\bibinfo  {journal} {J. Exp. Theor. Phys.}\ }\textbf {\bibinfo {volume} {87}},\ \bibinfo {pages} {310} (\bibinfo {year} {1998})}\BibitemShut {NoStop}%
\bibitem [{\citenamefont {Loh}\ \emph {et~al.}(1990)\citenamefont {Loh}, \citenamefont {Gubernatis}, \citenamefont {Scalettar}, \citenamefont {White}, \citenamefont {Scalapino},\ and\ \citenamefont {Sugar}}]{Loh1990}%
  \BibitemOpen
  \bibfield  {author} {\bibinfo {author} {\bibfnamefont {E.~Y.}\ \bibnamefont {Loh}}, \bibinfo {author} {\bibfnamefont {J.~E.}\ \bibnamefont {Gubernatis}}, \bibinfo {author} {\bibfnamefont {R.~T.}\ \bibnamefont {Scalettar}}, \bibinfo {author} {\bibfnamefont {S.~R.}\ \bibnamefont {White}}, \bibinfo {author} {\bibfnamefont {D.~J.}\ \bibnamefont {Scalapino}},\ and\ \bibinfo {author} {\bibfnamefont {R.~L.}\ \bibnamefont {Sugar}},\ }\href {https://doi.org/10.1103/PhysRevB.41.9301} {\bibfield  {journal} {\bibinfo  {journal} {Phys. Rev. B}\ }\textbf {\bibinfo {volume} {41}},\ \bibinfo {pages} {9301} (\bibinfo {year} {1990})}\BibitemShut {NoStop}%
\bibitem [{\citenamefont {Troyer}\ and\ \citenamefont {Wiese}(2005)}]{TroyerWiese2005}%
  \BibitemOpen
  \bibfield  {author} {\bibinfo {author} {\bibfnamefont {M.}~\bibnamefont {Troyer}}\ and\ \bibinfo {author} {\bibfnamefont {U.-J.}\ \bibnamefont {Wiese}},\ }\href {https://doi.org/10.1103/PhysRevLett.94.170201} {\bibfield  {journal} {\bibinfo  {journal} {Phys. Rev. Lett.}\ }\textbf {\bibinfo {volume} {94}},\ \bibinfo {pages} {170201} (\bibinfo {year} {2005})}\BibitemShut {NoStop}%
\bibitem [{\citenamefont {Marvian}\ \emph {et~al.}(2019)\citenamefont {Marvian}, \citenamefont {Lidar},\ and\ \citenamefont {Hen}}]{Marvian2019}%
  \BibitemOpen
  \bibfield  {author} {\bibinfo {author} {\bibfnamefont {M.}~\bibnamefont {Marvian}}, \bibinfo {author} {\bibfnamefont {D.~A.}\ \bibnamefont {Lidar}},\ and\ \bibinfo {author} {\bibfnamefont {I.}~\bibnamefont {Hen}},\ }\href {https://doi.org/10.1038/s41467-019-09501-6} {\bibfield  {journal} {\bibinfo  {journal} {Nat. Commun.}\ }\textbf {\bibinfo {volume} {10}},\ \bibinfo {pages} {1571} (\bibinfo {year} {2019})}\BibitemShut {NoStop}%
\bibitem [{\citenamefont {Hangleiter}\ \emph {et~al.}(2020)\citenamefont {Hangleiter}, \citenamefont {Roth}, \citenamefont {Nagaj},\ and\ \citenamefont {Eisert}}]{Hangleiter2020}%
  \BibitemOpen
  \bibfield  {author} {\bibinfo {author} {\bibfnamefont {D.}~\bibnamefont {Hangleiter}}, \bibinfo {author} {\bibfnamefont {I.}~\bibnamefont {Roth}}, \bibinfo {author} {\bibfnamefont {D.}~\bibnamefont {Nagaj}},\ and\ \bibinfo {author} {\bibfnamefont {J.}~\bibnamefont {Eisert}},\ }\href {https://doi.org/10.1126/sciadv.abb8341} {\bibfield  {journal} {\bibinfo  {journal} {Sci. Adv.}\ }\textbf {\bibinfo {volume} {6}},\ \bibinfo {pages} {eabb8341} (\bibinfo {year} {2020})}\BibitemShut {NoStop}%
\bibitem [{\citenamefont {M\"uhlbacher}\ and\ \citenamefont {Rabani}(2008)}]{Muhlbacher2008}%
  \BibitemOpen
  \bibfield  {author} {\bibinfo {author} {\bibfnamefont {L.}~\bibnamefont {M\"uhlbacher}}\ and\ \bibinfo {author} {\bibfnamefont {E.}~\bibnamefont {Rabani}},\ }\href {https://doi.org/10.1103/PhysRevLett.100.176403} {\bibfield  {journal} {\bibinfo  {journal} {Phys. Rev. Lett.}\ }\textbf {\bibinfo {volume} {100}},\ \bibinfo {pages} {176403} (\bibinfo {year} {2008})}\BibitemShut {NoStop}%
\bibitem [{\citenamefont {Cohen}\ \emph {et~al.}(2015)\citenamefont {Cohen}, \citenamefont {Gull}, \citenamefont {Reichman},\ and\ \citenamefont {Millis}}]{Cohen2015}%
  \BibitemOpen
  \bibfield  {author} {\bibinfo {author} {\bibfnamefont {G.}~\bibnamefont {Cohen}}, \bibinfo {author} {\bibfnamefont {E.}~\bibnamefont {Gull}}, \bibinfo {author} {\bibfnamefont {D.~R.}\ \bibnamefont {Reichman}},\ and\ \bibinfo {author} {\bibfnamefont {A.~J.}\ \bibnamefont {Millis}},\ }\href {https://doi.org/10.1103/PhysRevLett.115.266802} {\bibfield  {journal} {\bibinfo  {journal} {Phys. Rev. Lett.}\ }\textbf {\bibinfo {volume} {115}},\ \bibinfo {pages} {266802} (\bibinfo {year} {2015})}\BibitemShut {NoStop}%
\bibitem [{\citenamefont {Feynman}(1987)}]{Feynman1987}%
  \BibitemOpen
  \bibfield  {author} {\bibinfo {author} {\bibfnamefont {R.~P.}\ \bibnamefont {Feynman}},\ }in\ \href@noop {} {\emph {\bibinfo {booktitle} {Quantum Implications: Essays in Honour of David Bohm}}},\ \bibinfo {editor} {edited by\ \bibinfo {editor} {\bibfnamefont {B.~J.}\ \bibnamefont {Hiley}}\ and\ \bibinfo {editor} {\bibfnamefont {F.~D.}\ \bibnamefont {Peat}}}\ (\bibinfo  {publisher} {Routledge},\ \bibinfo {address} {London},\ \bibinfo {year} {1987})\ pp.\ \bibinfo {pages} {235--248}\BibitemShut {NoStop}%
\bibitem [{\citenamefont {Dalibard}\ \emph {et~al.}(1992)\citenamefont {Dalibard}, \citenamefont {Castin},\ and\ \citenamefont {M{\o}lmer}}]{Dalibard1992}%
  \BibitemOpen
  \bibfield  {author} {\bibinfo {author} {\bibfnamefont {J.}~\bibnamefont {Dalibard}}, \bibinfo {author} {\bibfnamefont {Y.}~\bibnamefont {Castin}},\ and\ \bibinfo {author} {\bibfnamefont {K.}~\bibnamefont {M{\o}lmer}},\ }\href {https://doi.org/10.1103/PhysRevLett.68.580} {\bibfield  {journal} {\bibinfo  {journal} {Phys. Rev. Lett.}\ }\textbf {\bibinfo {volume} {68}},\ \bibinfo {pages} {580} (\bibinfo {year} {1992})}\BibitemShut {NoStop}%
\bibitem [{\citenamefont {Drummond}\ and\ \citenamefont {Gardiner}(1980)}]{DrummondGardiner1980}%
  \BibitemOpen
  \bibfield  {author} {\bibinfo {author} {\bibfnamefont {P.~D.}\ \bibnamefont {Drummond}}\ and\ \bibinfo {author} {\bibfnamefont {C.~W.}\ \bibnamefont {Gardiner}},\ }\href {https://doi.org/10.1088/0305-4470/13/7/018} {\bibfield  {journal} {\bibinfo  {journal} {J. Phys. A: Math. Gen.}\ }\textbf {\bibinfo {volume} {13}},\ \bibinfo {pages} {2353} (\bibinfo {year} {1980})}\BibitemShut {NoStop}%
\bibitem [{\citenamefont {Polkovnikov}(2010)}]{Polkovnikov2010}%
  \BibitemOpen
  \bibfield  {author} {\bibinfo {author} {\bibfnamefont {A.}~\bibnamefont {Polkovnikov}},\ }\href {https://doi.org/10.1016/j.aop.2010.02.006} {\bibfield  {journal} {\bibinfo  {journal} {Ann. Phys.}\ }\textbf {\bibinfo {volume} {325}},\ \bibinfo {pages} {1790} (\bibinfo {year} {2010})}\BibitemShut {NoStop}%
\bibitem [{\citenamefont {Deuar}\ and\ \citenamefont {Drummond}(2002)}]{DeuarDrummond2002}%
  \BibitemOpen
  \bibfield  {author} {\bibinfo {author} {\bibfnamefont {P.}~\bibnamefont {Deuar}}\ and\ \bibinfo {author} {\bibfnamefont {P.~D.}\ \bibnamefont {Drummond}},\ }\href {https://doi.org/10.1103/PhysRevA.66.033812} {\bibfield  {journal} {\bibinfo  {journal} {Phys. Rev. A}\ }\textbf {\bibinfo {volume} {66}},\ \bibinfo {pages} {033812} (\bibinfo {year} {2002})}\BibitemShut {NoStop}%
\bibitem [{\citenamefont {Kamenev}(2011)}]{Kamenev2011}%
  \BibitemOpen
  \bibfield  {author} {\bibinfo {author} {\bibfnamefont {A.}~\bibnamefont {Kamenev}},\ }\href {https://doi.org/10.1017/CBO9781139003667} {\emph {\bibinfo {title} {Field Theory of Non-Equilibrium Systems}}}\ (\bibinfo  {publisher} {Cambridge University Press},\ \bibinfo {address} {Cambridge},\ \bibinfo {year} {2011})\BibitemShut {NoStop}%
\bibitem [{\citenamefont {Ferrie}\ and\ \citenamefont {Emerson}(2008)}]{FerrieEmerson2008}%
  \BibitemOpen
  \bibfield  {author} {\bibinfo {author} {\bibfnamefont {C.}~\bibnamefont {Ferrie}}\ and\ \bibinfo {author} {\bibfnamefont {J.}~\bibnamefont {Emerson}},\ }\href {https://doi.org/10.1088/1751-8113/41/35/352001} {\bibfield  {journal} {\bibinfo  {journal} {J. Phys. A: Math. Theor.}\ }\textbf {\bibinfo {volume} {41}},\ \bibinfo {pages} {352001} (\bibinfo {year} {2008})}\BibitemShut {NoStop}%
\bibitem [{\citenamefont {Ferrie}\ and\ \citenamefont {Emerson}(2009)}]{FerrieEmerson2009}%
  \BibitemOpen
  \bibfield  {author} {\bibinfo {author} {\bibfnamefont {C.}~\bibnamefont {Ferrie}}\ and\ \bibinfo {author} {\bibfnamefont {J.}~\bibnamefont {Emerson}},\ }\href {https://doi.org/10.1088/1367-2630/11/6/063040} {\bibfield  {journal} {\bibinfo  {journal} {New J. Phys.}\ }\textbf {\bibinfo {volume} {11}},\ \bibinfo {pages} {063040} (\bibinfo {year} {2009})}\BibitemShut {NoStop}%
\bibitem [{\citenamefont {Denzler}\ \emph {et~al.}(2026)\citenamefont {Denzler}, \citenamefont {Carrasco}, \citenamefont {Eisert},\ and\ \citenamefont {Guaita}}]{Denzler2026}%
  \BibitemOpen
  \bibfield  {author} {\bibinfo {author} {\bibfnamefont {J.}~\bibnamefont {Denzler}}, \bibinfo {author} {\bibfnamefont {J.}~\bibnamefont {Carrasco}}, \bibinfo {author} {\bibfnamefont {J.}~\bibnamefont {Eisert}},\ and\ \bibinfo {author} {\bibfnamefont {T.}~\bibnamefont {Guaita}},\ }\href {https://arxiv.org/abs/2601.05131} {\bibinfo {title} {Simulation of noisy quantum circuits using frame representations}} (\bibinfo {year} {2026}),\ \Eprint {https://arxiv.org/abs/2601.05131} {arXiv:2601.05131 [quant-ph]} \BibitemShut {NoStop}%
\bibitem [{\citenamefont {V{\"o}llering}(2020)}]{Vollering2020}%
  \BibitemOpen
  \bibfield  {author} {\bibinfo {author} {\bibfnamefont {F.}~\bibnamefont {V{\"o}llering}},\ }\href {https://doi.org/10.1214/20-ECP349} {\bibfield  {journal} {\bibinfo  {journal} {Electron. Commun. Probab.}\ }\textbf {\bibinfo {volume} {25}},\ \bibinfo {pages} {1} (\bibinfo {year} {2020})},\ \Eprint {https://arxiv.org/abs/2002.01805} {arXiv:2002.01805 [math.PR]} \BibitemShut {NoStop}%
\bibitem [{\citenamefont {Jin}(2026)}]{Jin2026}%
  \BibitemOpen
  \bibfield  {author} {\bibinfo {author} {\bibfnamefont {T.}~\bibnamefont {Jin}},\ }\href {https://doi.org/10.21468/SciPostPhys.21.3.059} {\bibfield  {journal} {\bibinfo  {journal} {SciPost Phys.}\ }\textbf {\bibinfo {volume} {21}},\ \bibinfo {pages} {059} (\bibinfo {year} {2026})},\ \Eprint {https://arxiv.org/abs/2502.10502} {arXiv:2502.10502 [cond-mat.stat-mech]} \BibitemShut {NoStop}%
\bibitem [{\citenamefont {L{\'o}io}\ \emph {et~al.}(2026)\citenamefont {L{\'o}io}, \citenamefont {De~Nardis},\ and\ \citenamefont {Jin}}]{Loio2026}%
  \BibitemOpen
  \bibfield  {author} {\bibinfo {author} {\bibfnamefont {H.}~\bibnamefont {L{\'o}io}}, \bibinfo {author} {\bibfnamefont {J.}~\bibnamefont {De~Nardis}},\ and\ \bibinfo {author} {\bibfnamefont {T.}~\bibnamefont {Jin}},\ }\href {https://arxiv.org/abs/2604.19889} {\bibinfo {title} {Quantum-to-classical computability transition via negative {M}arkov chains}} (\bibinfo {year} {2026}),\ \Eprint {https://arxiv.org/abs/2604.19889} {arXiv:2604.19889 [quant-ph]} \BibitemShut {NoStop}%
\bibitem [{\citenamefont {Aharonov}\ \emph {et~al.}(2023)\citenamefont {Aharonov}, \citenamefont {Gao}, \citenamefont {Landau}, \citenamefont {Liu},\ and\ \citenamefont {Vazirani}}]{Aharonov2023}%
  \BibitemOpen
  \bibfield  {author} {\bibinfo {author} {\bibfnamefont {D.}~\bibnamefont {Aharonov}}, \bibinfo {author} {\bibfnamefont {X.}~\bibnamefont {Gao}}, \bibinfo {author} {\bibfnamefont {Z.}~\bibnamefont {Landau}}, \bibinfo {author} {\bibfnamefont {Y.}~\bibnamefont {Liu}},\ and\ \bibinfo {author} {\bibfnamefont {U.}~\bibnamefont {Vazirani}},\ }in\ \href {https://doi.org/10.1145/3564246.3585234} {\emph {\bibinfo {booktitle} {Proceedings of the 55th Annual ACM Symposium on Theory of Computing (STOC 2023)}}}\ (\bibinfo  {publisher} {Association for Computing Machinery},\ \bibinfo {year} {2023})\ pp.\ \bibinfo {pages} {945--957}\BibitemShut {NoStop}%
\bibitem [{\citenamefont {Schuster}\ \emph {et~al.}(2024)\citenamefont {Schuster}, \citenamefont {Yin}, \citenamefont {Gao},\ and\ \citenamefont {Yao}}]{Schuster2024}%
  \BibitemOpen
  \bibfield  {author} {\bibinfo {author} {\bibfnamefont {T.}~\bibnamefont {Schuster}}, \bibinfo {author} {\bibfnamefont {C.}~\bibnamefont {Yin}}, \bibinfo {author} {\bibfnamefont {X.}~\bibnamefont {Gao}},\ and\ \bibinfo {author} {\bibfnamefont {N.~Y.}\ \bibnamefont {Yao}},\ }\href {https://arxiv.org/abs/2407.12768} {\bibinfo {title} {A polynomial-time classical algorithm for noisy quantum circuits}} (\bibinfo {year} {2024}),\ \Eprint {https://arxiv.org/abs/2407.12768} {arXiv:2407.12768 [quant-ph]} \BibitemShut {NoStop}%
\bibitem [{\citenamefont {Angrisani}\ \emph {et~al.}(2025)\citenamefont {Angrisani}, \citenamefont {Schmidhuber}, \citenamefont {Rudolph}, \citenamefont {Cerezo}, \citenamefont {Holmes},\ and\ \citenamefont {Huang}}]{Angrisani2024}%
  \BibitemOpen
  \bibfield  {author} {\bibinfo {author} {\bibfnamefont {A.}~\bibnamefont {Angrisani}}, \bibinfo {author} {\bibfnamefont {A.}~\bibnamefont {Schmidhuber}}, \bibinfo {author} {\bibfnamefont {M.~S.}\ \bibnamefont {Rudolph}}, \bibinfo {author} {\bibfnamefont {M.}~\bibnamefont {Cerezo}}, \bibinfo {author} {\bibfnamefont {Z.}~\bibnamefont {Holmes}},\ and\ \bibinfo {author} {\bibfnamefont {H.-Y.}\ \bibnamefont {Huang}},\ }\bibfield  {journal} {\bibinfo  {journal} {Phys. Rev. Lett.}\ }\textbf {\bibinfo {volume} {135}},\ \href {https://doi.org/10.1103/lh6x-7rc3} {10.1103/lh6x-7rc3} (\bibinfo {year} {2025}),\ \Eprint {https://arxiv.org/abs/2409.01706} {arXiv:2409.01706 [quant-ph]} \BibitemShut {NoStop}%
\bibitem [{\citenamefont {Facelli}\ \emph {et~al.}(2026)\citenamefont {Facelli}, \citenamefont {Fawzi}, \citenamefont {Fawzi}, \citenamefont {Rouz{\'e}}, \citenamefont {Slezak},\ and\ \citenamefont {Stilck~Fran{\c{c}}a}}]{facelli2026fastconvergencepropagationalgorithms}%
  \BibitemOpen
  \bibfield  {author} {\bibinfo {author} {\bibfnamefont {G.}~\bibnamefont {Facelli}}, \bibinfo {author} {\bibfnamefont {H.}~\bibnamefont {Fawzi}}, \bibinfo {author} {\bibfnamefont {O.}~\bibnamefont {Fawzi}}, \bibinfo {author} {\bibfnamefont {C.}~\bibnamefont {Rouz{\'e}}}, \bibinfo {author} {\bibfnamefont {S.}~\bibnamefont {Slezak}},\ and\ \bibinfo {author} {\bibfnamefont {D.}~\bibnamefont {Stilck~Fran{\c{c}}a}},\ }\href {https://arxiv.org/abs/2610.06769} {\bibinfo {title} {Fast convergence of propagation algorithms for open quantum systems}} (\bibinfo {year} {2026}),\ \Eprint {https://arxiv.org/abs/2610.06769} {arXiv:2610.06769 [quant-ph]} \BibitemShut {NoStop}%
\bibitem [{\citenamefont {Angrisani}\ \emph {et~al.}(2026)\citenamefont {Angrisani}, \citenamefont {Puig}, \citenamefont {Teng},\ and\ \citenamefont {Holmes}}]{angrisani2026dissipationacceleratesquantumclassical}%
  \BibitemOpen
  \bibfield  {author} {\bibinfo {author} {\bibfnamefont {A.}~\bibnamefont {Angrisani}}, \bibinfo {author} {\bibfnamefont {R.}~\bibnamefont {Puig}}, \bibinfo {author} {\bibfnamefont {Y.}~\bibnamefont {Teng}},\ and\ \bibinfo {author} {\bibfnamefont {Z.}~\bibnamefont {Holmes}},\ }\href {https://arxiv.org/abs/2609.40174} {\bibinfo {title} {Dissipation accelerates quantum and classical simulation of open-system dynamics}} (\bibinfo {year} {2026}),\ \Eprint {https://arxiv.org/abs/2609.40174} {arXiv:2609.40174 [quant-ph]} \BibitemShut {NoStop}%
\bibitem [{\citenamefont {Gillespie}(2007)}]{gillespie2007stochastic}%
  \BibitemOpen
  \bibfield  {author} {\bibinfo {author} {\bibfnamefont {D.~T.}\ \bibnamefont {Gillespie}},\ }\href {https://doi.org/10.1146/annurev.physchem.58.032806.104637} {\bibfield  {journal} {\bibinfo  {journal} {Annu. Rev. Phys. Chem.}\ }\textbf {\bibinfo {volume} {58}},\ \bibinfo {pages} {35} (\bibinfo {year} {2007})}\BibitemShut {NoStop}%
\bibitem [{\citenamefont {Fitzsimmons}\ and\ \citenamefont {Pitman}(1999)}]{FitzsimmonsPitman1999FeynmanKac}%
  \BibitemOpen
  \bibfield  {author} {\bibinfo {author} {\bibfnamefont {P.~J.}\ \bibnamefont {Fitzsimmons}}\ and\ \bibinfo {author} {\bibfnamefont {J.}~\bibnamefont {Pitman}},\ }\href {https://doi.org/10.1016/S0304-4149(98)00081-7} {\bibfield  {journal} {\bibinfo  {journal} {Stochastic Process. Appl.}\ }\textbf {\bibinfo {volume} {79}},\ \bibinfo {pages} {117} (\bibinfo {year} {1999})}\BibitemShut {NoStop}%
\bibitem [{\citenamefont {Del~Moral}(2004)}]{DelMoral2004FeynmanKac}%
  \BibitemOpen
  \bibfield  {author} {\bibinfo {author} {\bibfnamefont {P.}~\bibnamefont {Del~Moral}},\ }\href {https://doi.org/10.1007/978-1-4684-9393-1} {\emph {\bibinfo {title} {{F}eynman--{K}ac Formulae: Genealogical and Interacting Particle Systems with Applications}}},\ Probability and Its Applications\ (\bibinfo  {publisher} {Springer},\ \bibinfo {address} {New York},\ \bibinfo {year} {2004})\BibitemShut {NoStop}%
\bibitem [{\citenamefont {Hein}\ \emph {et~al.}(2004)\citenamefont {Hein}, \citenamefont {Eisert},\ and\ \citenamefont {Briegel}}]{Hein_2004}%
  \BibitemOpen
  \bibfield  {author} {\bibinfo {author} {\bibfnamefont {M.}~\bibnamefont {Hein}}, \bibinfo {author} {\bibfnamefont {J.}~\bibnamefont {Eisert}},\ and\ \bibinfo {author} {\bibfnamefont {H.~J.}\ \bibnamefont {Briegel}},\ }\href {https://doi.org/10.1103/PhysRevA.69.062311} {\bibfield  {journal} {\bibinfo  {journal} {Phys. Rev. A}\ }\textbf {\bibinfo {volume} {69}},\ \bibinfo {pages} {062311} (\bibinfo {year} {2004})}\BibitemShut {NoStop}%
\bibitem [{\citenamefont {Devetak}\ and\ \citenamefont {Winter}(2005)}]{Devetak_2005}%
  \BibitemOpen
  \bibfield  {author} {\bibinfo {author} {\bibfnamefont {I.}~\bibnamefont {Devetak}}\ and\ \bibinfo {author} {\bibfnamefont {A.}~\bibnamefont {Winter}},\ }\href {https://doi.org/10.1098/rspa.2004.1372} {\bibfield  {journal} {\bibinfo  {journal} {Proc. R. Soc. A}\ }\textbf {\bibinfo {volume} {461}},\ \bibinfo {pages} {207} (\bibinfo {year} {2005})}\BibitemShut {NoStop}%
\bibitem [{\citenamefont {T{\'o}th}\ and\ \citenamefont {Apellaniz}(2014)}]{Toth2014Review}%
  \BibitemOpen
  \bibfield  {author} {\bibinfo {author} {\bibfnamefont {G.}~\bibnamefont {T{\'o}th}}\ and\ \bibinfo {author} {\bibfnamefont {I.}~\bibnamefont {Apellaniz}},\ }\href {https://doi.org/10.1088/1751-8113/47/42/424006} {\bibfield  {journal} {\bibinfo  {journal} {J. Phys. A: Math. Theor.}\ }\textbf {\bibinfo {volume} {47}},\ \bibinfo {pages} {424006} (\bibinfo {year} {2014})},\ \Eprint {https://arxiv.org/abs/1405.4878} {arXiv:1405.4878} \BibitemShut {NoStop}%
\bibitem [{\citenamefont {Kossakowski}\ \emph {et~al.}(1977)\citenamefont {Kossakowski}, \citenamefont {Frigerio}, \citenamefont {Gorini},\ and\ \citenamefont {Verri}}]{Kossakowski1977}%
  \BibitemOpen
  \bibfield  {author} {\bibinfo {author} {\bibfnamefont {A.}~\bibnamefont {Kossakowski}}, \bibinfo {author} {\bibfnamefont {A.}~\bibnamefont {Frigerio}}, \bibinfo {author} {\bibfnamefont {V.}~\bibnamefont {Gorini}},\ and\ \bibinfo {author} {\bibfnamefont {M.}~\bibnamefont {Verri}},\ }\href {https://doi.org/10.1007/BF01625769} {\bibfield  {journal} {\bibinfo  {journal} {Commun. Math. Phys.}\ }\textbf {\bibinfo {volume} {57}},\ \bibinfo {pages} {97} (\bibinfo {year} {1977})}\BibitemShut {NoStop}%
\bibitem [{\citenamefont {Anderson}(2007)}]{Anderson2007}%
  \BibitemOpen
  \bibfield  {author} {\bibinfo {author} {\bibfnamefont {D.~F.}\ \bibnamefont {Anderson}},\ }\href {https://doi.org/10.1063/1.2799998} {\bibfield  {journal} {\bibinfo  {journal} {J. Chem. Phys.}\ }\textbf {\bibinfo {volume} {127}},\ \bibinfo {pages} {214107} (\bibinfo {year} {2007})}\BibitemShut {NoStop}%
\end{thebibliography}%
\appendix
\onecolumngrid
\newpage

\section{Proof of the signed CTMC representation}
\label{app:signed-ctmc-proof}

Here we prove Theorem~\ref{thm:signed-ctmc}.
We recall the relevant definitions for convenience. For a real matrix $M$,
define for $x\neq y$
\begin{equation}
  q_{xy}=\abs{M_{xy}},
  \qquad
  \sigma_{xy}=\sgn(M_{xy}),
  \qquad
  q_x=\sum_{y\neq x}q_{xy},
\end{equation}
and
\begin{equation}
  V_x=M_{xx}+q_x.
\end{equation}

\begin{proof}[Proof of Theorem~\ref{thm:signed-ctmc}]
Let $g:\cX\to\mathbb C$ be an arbitrary function and define
\[
    u_x(t)
    :=
    \E_{X_0=x}\!\left[
        S_t
        \exp\!\left(\int_0^t V_{X_u}\,du\right)
        g(X_t)
    \right].
\]

Condition on the evolution during the initial interval $[0,dt]$.
With probability $1-q_xdt+o(dt)$, no jump occurs, and the
continuation value is $u_x(t)$. A jump from $x$ to $y$ occurs
with probability $q_{xy}dt+o(dt)$, contributes the sign
$\sigma_{xy}$, and gives continuation value $u_y(t)$.
The probability of two or more jumps is $O(dt^2)$.
Thus, by the Markov property,
\[
    u_x(t+dt)
    =
    e^{V_xdt}
    \left[
        (1-q_xdt)u_x(t)
        +
        \sum_{y\neq x}q_{xy}dt\,\sigma_{xy}u_y(t)
    \right]
    +o(dt).
\]
Here, replacing the potential accumulated during the initial
interval by $V_xdt$ changes the expectation by $O(dt^2)$:
the discrepancy is $O(dt)$ on an event of probability $O(dt)$.
All error terms are controlled because the state space is finite.

Expanding the exponential, subtracting $u_x(t)$, and dividing
by $dt$ gives, as $dt\to0$,
\[
    \frac{d}{dt}u_x(t)
    =
    (V_x-q_x)u_x(t)
    +
    \sum_{y\neq x}q_{xy}\sigma_{xy}u_y(t)
    =
    \sum_yM_{xy}u_y(t),
\]
where we used $V_x=M_{xx}+q_x$ and
$q_{xy}\sigma_{xy}=M_{xy}$.

At $t=0$, the sign is the empty product $S_0=1$ and
\[
    \exp\!\left(\int_0^0V_{X_u}\,du\right)=1,
\]
so $u_x(0)=g(x)$. Hence $u$ solves
$\dot u=Mu$ with initial condition $u(0)=g$.
Uniqueness of this finite-dimensional linear initial-value
problem yields $u(t)=e^{tM}g$.

To identify this scalar identity with the operator evolution, let
$\varphi:\cB(\cH)\to\mathbb C$ be any linear functional,
and apply the result above with $g(y)=\varphi(F_y)$. Set
$v_x(t):=\varphi\!\left(e^{t\cL^\star}(F_x)\right)$.
Using $\cL^\star(F_x)=\sum_yM_{xy}F_y$ gives
\[
    \frac{d}{dt}v_x(t)
    =\varphi\!\left(e^{t\cL^\star}\cL^\star(F_x)\right)
    =\sum_y M_{xy}v_y(t),
    \qquad v_x(0)=\varphi(F_x)=g(x).
\]
Thus $v(t)=u(t)$ by uniqueness, and therefore
\begin{align*}
    \varphi\!\left(e^{t\cL^\star}(F_x)\right)
    &=\E_{X_0=x}\!\left[W_t\,\varphi(F_{X_t})\right]\\
    &=\varphi\!\left(\E_{X_0=x}[W_tF_{X_t}]\right).
\end{align*}
Since this equality holds for every linear functional $\varphi$,
the operators themselves are equal:
\[
    e^{t\cL^\star}(F_x)
    =\E_{X_0=x}[W_tF_{X_t}],
\]
as claimed.
\end{proof}

\section{Gauge kernel of the Pauli-parity frame}
\label{app:gauge-kernel}
\begin{proof}[Proof of Lemma~\ref{lem:parity-gauge-kernel}]
Fix a source row $(r,R)$ and suppress it from the notation. Using
\[
F_{s,P}=\frac12(\1+sP),
\]
we have
\begin{align}
\sum_{s=\pm1}\sum_{P\in\Ptimes}\Lambda_{s,P}F_{s,P}
={}&
\frac12
\left(
\sum_{s=\pm1}\sum_{P\in\Ptimes}\Lambda_{s,P}
\right)\1
\nonumber\\
&+
\frac12
\sum_{P\in\Ptimes}
\left(
\Lambda_{+,P}-\Lambda_{-,P}
\right)P.
\end{align}
Since $\{\1\}\cup\Ptimes$ is a linearly independent basis, this
operator vanishes if and only if
\[
\sum_{s=\pm1}\sum_{P\in\Ptimes}\Lambda_{s,P}=0
\]
and
\[
\Lambda_{+,P}=\Lambda_{-,P}
\qquad
\text{for every }P\in\Ptimes.
\]
Restoring the source-row indices gives the stated conditions.
\end{proof}

\section{The Gillespie algorithm and event-count bounds}
\label{app:gillespie}

Let $M$ be a real matrix indexed by a finite state space $\mathcal X$, with
$q_{xy}=|M_{xy}|$ for $x\neq y$, and write
\begin{equation}
    q_x:=\sum_{y\neq x}q_{xy},
    \qquad
    \sigma_{xy}:=\sgn(M_{xy}),
    \qquad
    V_x:=M_{xx}+q_x
\end{equation}
as in Section~\ref{subsec:signed-ctmc}, so that $q_x$ is the total exit rate
from $x$ of the proposal chain $X_t$. The core feature powering the Gillespie algorithm is that when the chain is in state $x$ with
$q_x>0$, it remains there for a holding time distributed as
$\operatorname{Exp}(q_x)$ and then jumps to $y\neq x$ with probability
$q_{xy}/q_x$. Thus the simulation strategy is to repeatedly sample transition times $h$ and states to jump to, until the sum of all the sampled $h$'s exceeds the desired total simulation time $t$. We modify the algorithm below to additionally track the two path functionals that carry the
sign and weight of $M$: the accumulated sign $S_t$, which is multiplied by
$\sigma_{xy}$ at each jump $x\to y$, and the accumulated potential
$\Gamma_t=\int_0^tV_{X_u}\,du$. Since $V_x$ is constant between jumps, the
latter is a sum of terms $V_xh$ over holding intervals of length $h$. Both
quantities are computed from the row of $M$ already enumerated to obtain
$q_x$, and the algorithm returns $(X_t,S_t,\Gamma_t)$, from which
$W_t=S_te^{\Gamma_t}$ in the notation of
Theorem~\ref{thm:signed-ctmc}. When $M$ is a genuine CTMC generator,
$V_x=0$ and $\sigma_{xy}=+1$ for all $x,y$, so $S_t=1$, $\Gamma_t=0$, and
the algorithm reduces to ordinary Gillespie sampling.

\begin{algorithm}[H]
\caption{Gillespie simulation of the signed CTMC with path functionals}
\label{alg:Gillespie}
\begin{algorithmic}[1]
    \Require Initial state $x_0$, final time $t$, and row access to $M$
    \State $s\gets0$, $x\gets x_0$, $\varsigma\gets1$, $\Gamma\gets0$
    \While{$s<t$}
        \State Obtain $M_{xx}$ and the nonzero entries $\{(y,M_{xy}):y\neq x\}$;
               compute $q_x=\sum_{y\neq x}|M_{xy}|$ and $V_x=M_{xx}+q_x$
        \If{$q_x=0$}
            \State $\Gamma\gets\Gamma+V_x(t-s)$
            \State \Return $(x,\varsigma,\Gamma)$ \Comment{$x$ is absorbing}
        \EndIf
        \State Draw $W\sim\operatorname{Exp}(q_x)$ and set $h\gets\min\{W,\,t-s\}$
        \State $\Gamma\gets\Gamma+V_xh$
        \If{$s+W\geq t$}
            \State \Return $(x,\varsigma,\Gamma)$ \Comment{No further jump before time $t$}
        \EndIf
        \State Draw $y\neq x$ with probability $|M_{xy}|/q_x$
        \State $\varsigma\gets\varsigma\,\sgn(M_{xy})$, $s\gets s+W$, $x\gets y$
    \EndWhile
    \State \Return $(x,\varsigma,\Gamma)$
\end{algorithmic}
\end{algorithm}

The runtime is controlled by the number of genuine state changes of the proposal chain. Let $J_t$ denote the number of such jumps before time $t$. The following lemma which will be used in the subsequent proof of Proposition~\ref{prop:general-complexity} shows that the number of jumps $J_t$ during the simulation is stochastically dominated by a Poisson process with a rate equal to the maximum total exit rate $q_{\max}$.

\begin{lemma}[Poisson domination and runtime for the proposal chain]
\label{lem:gillespie-poisson-domination}
Let $(X_t)$ be a CTMC on a finite state space $\cX$ with jump rates $q_{xy}\geq0$ for $x\neq y$, and set
\begin{equation}
    q_x:=\sum_{y\neq x}q_{xy},
    \qquad
    q_{\max}:=\max_xq_x<\infty,
    \qquad
    \mu:=tq_{\max}.
\end{equation}
Let $J_t$ be the number of jumps of the chain before time $t$. Then:
\begin{enumerate}
    \item[(i)] There is a coupling of the chain with a rate-$q_{\max}$ Poisson process $\Pi$ such that $J_t\leq\Pi(t)$ almost surely.
    \item[(ii)] $\E[J_t]\leq tq_{\max}$.
    \item[(iii)] For every $\delta\in(0,1)$,
    \begin{equation}
        \Prob(J_t>K_\delta)\leq\delta,
        \qquad
        K_\delta:=\left\lceil(e-1)tq_{\max}+\log(1/\delta)\right\rceil.
        \label{eq:gillespie-jump-tail}
    \end{equation}
\end{enumerate}
\end{lemma}

\begin{proof}
If $q_{\max}=0$, every state is absorbing, $J_t=0$, and all claims are immediate. Hence assume $q_{\max}>0$.

\emph{(i)} We construct the two processes on one probability space. Let $\Pi$ be a homogeneous Poisson process of rate $q_{\max}$, and call its event times \emph{candidate events}. Initialize a process $Y$ in the same state as the chain. At a candidate event, with $x$ the state immediately before it, let
\begin{align}
    &Y:x\longrightarrow y
    &&\text{with probability }\frac{q_{xy}}{q_{\max}}\quad(y\neq x),
    \label{eq:uniformization-real-jump}\\
    &Y:x\longrightarrow x
    &&\text{with probability }1-\frac{q_x}{q_{\max}}.
    \label{eq:uniformization-virtual-jump}
\end{align}
These probabilities are nonnegative and sum to one because $q_x\leq q_{\max}$. An event of the second type is a \emph{virtual jump}: $\Pi$ increments but the state does not change.

We verify that the genuine jumps of $Y$ obey Gillespie's rule. If $q_x=0$, every candidate event is virtual and $x$ is absorbing, as required. Otherwise, while the state remains $x$, each candidate event is a genuine jump with probability $q_x/q_{\max}$. If $W_x$ is the waiting time to the first genuine jump, then, using the Poisson generating function $\E[z^{\Pi(s)}]=e^{q_{\max}s(z-1)}$ with $z=1-q_x/q_{\max}$,
\begin{align}
    \Prob(W_x>s)
    &=\E\!\left[\left(1-\frac{q_x}{q_{\max}}\right)^{\Pi(s)}\right]
    =\exp\!\left(q_{\max}s\left[1-\frac{q_x}{q_{\max}}-1\right]\right)
    =e^{-q_xs}.
    \label{eq:uniformization-holding-time}
\end{align}
Thus $W_x\sim\operatorname{Exp}(q_x)$. Conditional on a candidate event being a genuine jump, its destination is $y\neq x$ with probability
\begin{equation}
    \frac{q_{xy}/q_{\max}}{q_x/q_{\max}}=\frac{q_{xy}}{q_x}.
\end{equation}
After each genuine jump the same construction restarts from the new state, so $Y$ has the same successive holding-time and destination distributions as the chain. Every genuine jump of $Y$ occurs at a candidate event of $\Pi$, hence $J_t\leq\Pi(t)$ on every sample path.

\emph{(ii)} Since $\Pi(t)\sim\operatorname{Pois}(\mu)$, taking expectations in (i) gives $\E[J_t]\leq\mu$.

\emph{(iii)} For $K\geq0$, Markov's inequality applied to $e^{\Pi(t)}$ and the Poisson moment-generating function give
\begin{equation}
    \Prob(J_t>K)\leq\Prob(\Pi(t)>K)\leq e^{-K}\,\E\bigl[e^{\Pi(t)}\bigr]=\exp\bigl((e-1)\mu-K\bigr).
\end{equation}
Substituting $K=K_\delta\geq(e-1)\mu+\log(1/\delta)$ gives the bound $\delta$.
\end{proof}

We recall and expand on the access assumptions from the main text. We assume row access to $M$ in the following sense: on input $x$, an oracle returns the diagonal entry $M_{xx}$ and the list
\begin{equation}
    \mathcal{M}(x):=\bigl\{(y,M_{xy}):y\neq x,\ M_{xy}\neq0\bigr\}
\end{equation}
in time $T_{\rm row}(x)$. Write $d(x):=|\mathcal{M}(x)|$. Given this list, computing $q_x$ and $V_x$, drawing $y$ by a linear scan through the cumulative weights $|M_{xy}|$, and updating $(x,s,\varsigma,\Gamma)$ costs $\mathcal O(d(x)+1)$ arithmetic operations, where drawing an exponential variable is a unit-cost operation. We define the worst-case cost of one pass through the loop of Algorithm~\ref{alg:Gillespie} by
\begin{equation}
    C_M:=\max\Bigl\{1,\ \max_{x\in\cX}\bigl(T_{\rm row}(x)+d(x)\bigr)\Bigr\}.
    \label{eq:gillespie-pass-cost}
\end{equation}
By construction $C_M\geq S(M):=\max\{1,\max_xd(x)\}$, which is the row sparsity of the proposal rates $q_{xy}=|M_{xy}|$.

\begin{proof}[Proof of Proposition~\ref{prop:general-complexity}]
\emph{Unbiasedness and accuracy.}
Algorithm~\ref{alg:Gillespie} samples the proposal chain with rates
$q_{xy}=|M_{xy}|$ and records its jump signs and integrated potential.
It therefore returns $(X_t,S_t,\Gamma_t)$ in distribution, where
$\Gamma_t=\int_0^t V_{X_u}\,du$ and $W_t=S_te^{\Gamma_t}$.
By Theorem~\ref{thm:signed-ctmc} and the definition of $p_O$,
\begin{equation}
    \E[Y_k]
    =\sum_x\lambda_x^O\E_{X_0=x}\!\left[W_tg_{\rho_0}(X_t)\right]
    =\Tr\!\left[\rho_0e^{t\cL^\star}(O)\right]
    =\langle O\rangle_t.
\end{equation}
Moreover, $|S_t|=1$ and $\Gamma_t\leq tV_{\max}$, so
$|Y_k|\leq Y_{\max,t}$. Hoeffding's inequality gives
\begin{equation}
    \Prob\!\left(\left|\frac1N\sum_{k=1}^N Y_k
      -\langle O\rangle_t\right|>\eps\right)
    \leq 2\exp\!\left(-\frac{N\eps^2}{2Y_{\max,t}^2}\right)
    \leq\frac{\delta}{2},
\end{equation}
by the choice of $N$ in Eq.~\eqref{eq:general-sample-complexity}.

\emph{Runtime.}
Each Gillespie step requires one row query, sampling a holding time and
an outgoing transition, and updating the sign and potential. This costs
$\mathcal O(C_M)$ per step. If $J_t$ is the number of jumps, there are at
most $J_t+1$ steps. By Lemma~\ref{lem:gillespie-poisson-domination},
\begin{equation}
    \Prob\!\left(J_t>
      \left\lceil(e-1)tq_{\max}+\log\frac{2N}{\delta}\right\rceil
    \right)\leq\frac{\delta}{2N}.
\end{equation}
A union bound over the $N$ trajectories, including the costs
$T_{\rm samp}$ and $T_g$ per sample, gives the runtime bound
\eqref{eq:general-total-runtime} with probability at least
$1-\delta/2$. Combining this event with the accuracy bound proves the
proposition.
\end{proof}

\section{General parity-frame positivity and Schr\"odinger-picture formulation}
\label{app:schrodinger}

The main text treats unital Lindblad dynamics in the Heisenberg picture. Here
we first prove the parity-frame positivity criterion for an arbitrary
Hermiticity-preserving linear map, with no assumption of unitality or trace
preservation, and then specialize to the Schr\"odinger picture. 

\subsection{General parity-frame positivity criterion}
\label{subsec:general-parity-appendix}

Let $\cG:\cB(\cH)\to\cB(\cH)$ be Hermiticity preserving, with real
Pauli transfer coefficients defined by
\begin{equation}
    \cG(Q)=\sum_{R\in\cP_n}G_{QR}R,
    \qquad Q\in\cP_n.
    \label{eq:app-general-pauli-transfer}
\end{equation}
Unlike in the main text, both indices here include the identity. For each
$(s,P)\in\{\pm1\}\times\Ptimes$, set
\begin{align}
    m_{s,P}&:=G_{\1\1}+sG_{P\1},\nonumber\\
    v_{s,P}(R)&:=G_{\1 R}+sG_{PR},\qquad R\in\Ptimes,\nonumber\\
    \kappa_{s,P}&:=\sum_{\substack{R\in\Ptimes\\R\neq P}}|v_{s,P}(R)|.
    \label{eq:app-general-parity-data}
\end{align}
The quantity $\kappa_{s,P}$ is the smallest total nonnegative rate available
for transitions that change the Pauli string $P$.
The action of $\cG$ on the parity frame is
\begin{equation}
    \cG(F_{s,P})=\frac12\left(m_{s,P}\1+
       \sum_{R\in\Ptimes}v_{s,P}(R)R\right).
    \label{eq:app-general-parity-action}
\end{equation}

\begin{theorem}[General parity-frame positivity criterion]
\label{thm:app-general-parity-criterion}
There exists a frame transfer matrix for $\cG$ with nonnegative
off-diagonal entries if and only if
\begin{equation}
    m_{s,P}-s\,v_{s,P}(P)\geq\kappa_{s,P}
    \qquad\text{for all }s\in\{\pm1\},\;P\in\Ptimes.
    \label{eq:app-general-parity-condition}
\end{equation}
Every such transfer matrix, in any gauge, has row sums
\begin{equation}
    \sum_{r,R}M_{(s,P)(r,R)}=m_{s,P}.
    \label{eq:app-general-parity-row-sum}
\end{equation}
In particular, $\cG$ generates a genuine CTMC in the parity frame
if and only if \eqref{eq:app-general-parity-condition} holds and
$m_{s,P}=0$ for every $(s,P)$.
\end{theorem}

\begin{proof}
For sufficiency, use $\1=F_{+,P}+F_{-,P}$ and
$R=F_{+,R}-F_{-,R}$ to get the canonical transfer matrix
\begin{equation}
    M^0_{(s,P)(r,R)}
    =\frac12\bigl[r\,v_{s,P}(R)+m_{s,P}\delta_{PR}\bigr].
    \label{eq:app-general-canonical-matrix}
\end{equation}
Add the row-wise gauge transformation
\begin{equation}
    \Lambda_{(s,P)(r,R)}=
    \begin{cases}
        \frac12|v_{s,P}(R)|,&R\neq P,\\[1mm]
        -\frac12\kappa_{s,P},&R=P.
    \end{cases}
    \label{eq:app-general-gauge}
\end{equation}
This does not depend on $r$ and has zero row sums, so
Lemma~\ref{lem:parity-gauge-kernel} guarantees that $M=M^0+\Lambda$
represents the same map. Written out,
\begin{align}
    M_{(s,P)(r,R)}
       &=\frac{|v_{s,P}(R)|+r\,v_{s,P}(R)}{2},
         &&R\neq P,\label{eq:app-general-other-axis}\\
    M_{(s,P)(-s,P)}
       &=\frac{m_{s,P}-s\,v_{s,P}(P)-\kappa_{s,P}}{2},
         \label{eq:app-general-flip}\\
    M_{(s,P)(s,P)}
       &=\frac{m_{s,P}+s\,v_{s,P}(P)-\kappa_{s,P}}{2}.
         \label{eq:app-general-diagonal}
\end{align}
The transitions with $R\neq P$ are nonnegative, so the only remaining
off-diagonal entry is the sign flip, and it is nonnegative exactly when
\eqref{eq:app-general-parity-condition} holds.

For necessity, fix a source $(s,P)$ in any transfer matrix with
nonnegative off-diagonal entries and write
$a_{r,R}=M_{(s,P)(r,R)}$. Comparing the identity and Pauli
coefficients in \eqref{eq:app-general-parity-action} gives
\begin{equation}
    \sum_{r,R}a_{r,R}=m_{s,P},\qquad
    a_{+,R}-a_{-,R}=v_{s,P}(R).
    \label{eq:app-general-matching}
\end{equation}
For $R\neq P$, both $a_{+,R}$ and $a_{-,R}$ are nonnegative, so
$a_{+,R}+a_{-,R}\geq|v_{s,P}(R)|$. Therefore
\begin{align}
    m_{s,P}-s\,v_{s,P}(P)
    &=2a_{-s,P}+\sum_{R\neq P}(a_{+,R}+a_{-,R})\nonumber\\
    &\geq\kappa_{s,P},
\end{align}
which proves necessity. The first identity in
\eqref{eq:app-general-matching} holds for any transfer matrix, so it
gives the stated row sum and settles the CTMC claim as well.
Finally, the gauge above reaches the smallest possible total
nonnegative off-axis rate, $\kappa_{s,P}$, and so leaves as much rate as
possible for the same-axis flip.
\end{proof}

In the Heisenberg picture, $\cG=\cL^\star$ satisfies
$\cG(\1)=0$ by trace preservation. Writing
$\cL^\star(P)=b_P\1+\sum_{R\in\Ptimes}L_{PR}R$, the criterion
becomes
\begin{equation}
    -L_{PP}\geq |b_P|+
      \sum_{\substack{R\in\Ptimes\\R\neq P}}|L_{PR}|.
    \label{eq:app-heisenberg-general-condition}
\end{equation}
The row sums are $s b_P$, so a genuine CTMC requires $b_P=0$ for every $P$,
i.e.\ $\cL$ must be unital. In that case,
\eqref{eq:app-heisenberg-general-condition} reduces to the main-text
Theorem~\ref{thm:exact-parity-criterion}.

\subsection{Schr\"odinger-picture transfer matrix and estimator}
\label{subsec:schrodinger-general}

In the Schr\"odinger picture we propagate the initial state rather than
the observable. Let $M^{\mathrm S}$ be a frame transfer matrix of
$\cL$, so that $\cL(F_x)=\sum_yM^{\mathrm S}_{xy}F_y$. Write
\begin{equation}
    \rho_0=\sum_x\lambda_x^\rho F_x,\qquad
    g_O(y):=\Tr[F_yO],\qquad
    p_\rho(x):=\frac{|\lambda_x^\rho|}{\norm{\lambda^\rho}_1},
    \quad \norm{\lambda^\rho}_1:=\sum_x|\lambda_x^\rho|.
    \label{eq:schrodinger-coefficient-norm}
\end{equation}
By Theorem~\ref{thm:signed-ctmc}, the estimator
\begin{equation}
    Y_t^{\mathrm S}
    =\norm{\lambda^\rho}_1\sgn(\lambda^\rho_{X_0})
      W_t\,g_O(X_t),\qquad X_0\sim p_\rho,
    \label{eq:general-schrodinger-estimator}
\end{equation}
is unbiased for $\langle O\rangle_t=\Tr[Oe^{t\cL}(\rho_0)]$.

\begin{proposition}[Schr\"odinger-picture estimator]
\label{prop:schrodinger-estimator}
Proposition~\ref{prop:general-complexity} holds for
\eqref{eq:general-schrodinger-estimator} with
$(M,\lambda^O,g_{\rho_0})$ replaced by
$(M^{\mathrm S},\lambda^\rho,g_O)$.
\end{proposition}

For an equal-trace frame, every transfer matrix of a trace-preserving
Schr\"odinger generator has vanishing row sums, since
$\sum_yM^{\mathrm S}_{xy}
=f^{-1}\Tr[\cL(F_x)]=0$ when $\Tr[F_x]=f\neq0$.
So no Feynman--Kac potential arises from row nonconservation in this
picture, though negative off-diagonal entries can still introduce
signs and weights.

\subsection{Schr\"odinger-picture positivity criterion}
\label{subsec:schrodinger-positivity}

Trace preservation means that the Pauli expansions of $\cL(\1)$
and $\cL(P)$ have no identity component. Write
\begin{equation}
    \cL(\1)=\sum_{R\in\Ptimes}u_RR,\qquad
    \cL(P)=\sum_{R\in\Ptimes}S_{PR}R.
    \label{eq:schrodinger-parity-pauli-transfer}
\end{equation}
Applying the theorem above, we have $m_{s,P}=0$ and
$v_{s,P}(R)=u_R+sS_{PR}$.

\begin{corollary}[Schr\"odinger-picture positivity criterion]
\label{cor:schrodinger-parity-criterion}
The parity frame admits an unweighted positive CTMC generator
$M^{\mathrm S}$ if and only if
\begin{equation}
    -S_{PP}-s\,u_P
    \geq\sum_{\substack{R\in\Ptimes\\R\neq P}}
       |u_R+sS_{PR}|
    \qquad\forall\,s\in\{\pm1\},\;P\in\Ptimes.
    \label{eq:schrodinger-parity-condition}
\end{equation}
\end{corollary}

\begin{proof}
Apply Theorem~\ref{thm:app-general-parity-criterion} with
$\cG=\cL$. The row sums vanish by trace preservation, and
\eqref{eq:app-general-parity-condition} becomes
\eqref{eq:schrodinger-parity-condition}.
\end{proof}

For unital $\cL$, $u_R=0$ and $S=L^{\mathsf T}$, where
$L$ is the Heisenberg Pauli transfer matrix, and the criterion
reduces to $-S_{PP}\geq\sum_{R\neq P}|S_{PR}|$. Non-unitality
enters only through $u_R$ in the rates; row-sum conservation in the
Schr\"odinger picture is unaffected.

\paragraph*{Single-site noise.}
For $\cL=-i[H,\cdot]+\sum_j\cD_j$ with unital one-site noise,
the local Pauli blocks are the transposes of the Heisenberg blocks
$G^{(j)}$ in Eq.~\eqref{eq:local-generator-block}. Theorem~\ref{thm:exact-local-threshold}
therefore applies, with the margins
\eqref{eq:local-single-site-margin} computed from $G^{(j),\mathsf T}$.
For depolarizing noise the margins are the same in
both pictures, so Corollaries~\ref{cor:local-depolarizing-noise}--
\ref{cor:power-law-hamiltonians} hold unchanged. For non-unital
one-site noise, one has to use the general criterion
\eqref{eq:schrodinger-parity-condition} and keep the $u_R$
terms.

\section{Evaluating the terminal function for stabilizer initial states}
\label{app:stabilizer-terminal}

This appendix explains how when the initial state $\rho_0$ is a pure stabilizer state, the terminal
function $g_{\rho_0}$ in the Heisenberg-picture estimator can be computed
efficiently. The Pauli-parity frame is
$F_{s,P}=\tfrac12(\1+sP)$ for $s\in\{\pm1\}$ and $P\in\Ptimes$, so
\begin{equation}
    g_{\rho_0}(s,P):=\Tr[\rho_0F_{s,P}]
    =\frac12\bigl[1+s\Tr[\rho_0P]\bigr].
    \label{eq:stabilizer-terminal-definition}
\end{equation}

Write $\rho_0=\ketbra{\psi_0}{\psi_0}$, and let $G_1,\ldots,G_n$ be $n$
independent, commuting signed Pauli generators with
$G_j\ket{\psi_0}=\ket{\psi_0}$. They generate the stabilizer group
$\mathsf S_{\rho_0}=\langle G_1,\ldots,G_n\rangle$, which does not
contain $-\1$. The state is the product of the projectors onto the
$+1$ eigenspaces of the generators, and expanding that product gives
\begin{equation}
    \rho_0=\prod_{j=1}^n\frac{\1+G_j}{2}
    =\frac{1}{2^n}\sum_{S\in\mathsf S_{\rho_0}}S.
    \label{eq:stabilizer-projector-terminal}
\end{equation}
Since $\Tr[PQ]=2^n\delta_{P,Q}$ for $P,Q\in\cP_n$ (taking the
standard convention of positive Pauli phases),
Eq.~\eqref{eq:stabilizer-projector-terminal} gives
\begin{equation}
    \Tr[\rho_0P]=
    \begin{cases}
        +1,&P\in\mathsf S_{\rho_0},\\
        -1,&-P\in\mathsf S_{\rho_0},\\
         0,&\text{otherwise}.
    \end{cases}
    \label{eq:stabilizer-pauli-expectation}
\end{equation}
Plugging this into Eq.~\eqref{eq:stabilizer-terminal-definition}, we get
\begin{equation}
    \displaystyle
    g_{\rho_0}(s,P)=
    \begin{cases}
        (1+s)/2,&P\in\mathsf S_{\rho_0},\\
        (1-s)/2,&-P\in\mathsf S_{\rho_0},\\
        1/2,&\text{otherwise}.
    \end{cases}
    \label{eq:stabilizer-terminal-rule}
\end{equation}
So $g_{\rho_0}(s,P)$ only ever takes the values $0$, $1/2$, or $1$.

\paragraph{Efficient evaluation.}
To test membership in $\mathsf S_{\rho_0}$, we ignore signs and
represent each Pauli string by its binary symplectic vector in
$\mathbb F_2^{2n}$. A query string $P$ matches a stabilizer element up
to sign exactly when its vector lies in the span of the $n$ generator
vectors. Gaussian elimination decides whether it does, and if so returns
coefficients $a_j\in\{0,1\}$ with
\begin{equation}
    G_1^{a_1}\cdots G_n^{a_n}=\eta P,
    \qquad \eta\in\{\pm1\}.
    \label{eq:stabilizer-terminal-membership}
\end{equation}
The sign $\eta$ comes from multiplying the \emph{signed} generators
together; the binary vectors alone cannot tell $P$ from $-P$. If a
solution exists then $\Tr[\rho_0P]=\eta$, and otherwise
$\Tr[\rho_0P]=0$. The row-echelon form is computed once at a cost of
$O(n^3)$, and after that each query, sign included, takes $O(n^2)$
operations.

\section{Magic and entanglement certificates for the expander dynamics}
\label{app:expander-resources}
 
This appendix proves the stabilizer bound for the witness
$W_{ab}$ in Eq.~\eqref{eq:expander-resources-magic-witness} and derives the
distillable-entanglement certificate in
Eq.~\eqref{eq:expander-resources-distillable}. Throughout, $G$ is the
\emph{original} interaction graph and $|G\rangle=U_G|+\rangle^{\otimes n}$ its
graph state, with $U_G=\prod_{\{i,j\}\in E}\mathrm{CZ}_{ij}$. In particular,
neither the stabilizers $K_i$ nor the cut rank $r$ involve the additional
coupling $gZ_aZ_b$.
 
\subsection{The five-term stabilizer witness}
 
Let $a,b$ be vertices at graph distance at least three, so that the supports
of $K_a$ and $K_b$ are disjoint. Since $U_G$ is Clifford, conjugation gives
\begin{equation}
    U_G^\dagger W_{ab}U_G
    =X_a+X_b-X_aX_b+Y_aZ_b+Z_aY_b
    =:\Phi_0 .
    \label{eq:app-resources-W0}
\end{equation}
With $\Pi=(\1+X_aX_b)/2$, direct Pauli multiplication gives
\begin{equation}
    \Phi_0-\1=2\Pi(X_a+Y_aZ_b-\1)\Pi .
    \label{eq:app-resources-factor}
\end{equation}
(On the $-1$ eigenspace of $X_aX_b$ one has $X_b=-X_a$ and
$Z_aY_b=-Y_aZ_b$, so $\Phi_0=\1$ there.) On the range of $\Pi$, the operators
$X_a$ and $Y_aZ_b$ anticommute and square to the identity, so they act as
logical Paulis.
 
Let $|\varphi\rangle$ be a pure stabilizer state. If $\Pi|\varphi\rangle\neq0$,
its normalization
\begin{equation}
    |\varphi_+\rangle=
    \frac{\Pi|\varphi\rangle}{\sqrt{\langle\varphi|\Pi|\varphi\rangle}}
\end{equation}
is again a stabilizer state, because $X_aX_b$ is a Pauli operator. In a
stabilizer state every Pauli expectation lies in $\{-1,0,1\}$, and two
anticommuting Paulis cannot both have nonzero expectation. Hence
$\langle X_a+Y_aZ_b\rangle_{\varphi_+}\leq1$. Combined with
Eq.~\eqref{eq:app-resources-factor}, this gives
$\langle\varphi|\Phi_0|\varphi\rangle\leq1$; the case
$\Pi|\varphi\rangle=0$ is immediate, since then
$\langle\varphi|\Phi_0|\varphi\rangle=1$. By convexity and Clifford invariance
of the set of stabilizer mixtures,
\begin{equation}
    \Tr[W_{ab}\sigma]\leq1
    \qquad\text{for all }\sigma\in\mathrm{STAB},
    \label{eq:app-resources-stabilizer-bound}
\end{equation}
where $\mathrm{STAB}$ is the convex hull of pure stabilizer states.
 
The witness also yields a quantitative bound on nonstabilizerness. On the range
of $\Pi$ the sum of the two logical Paulis has eigenvalues $\pm\sqrt2$, while
$\Phi_0=\1$ on the orthogonal subspace, so
\begin{equation}
    \lambda_{\max}(W_{ab})=-1+2\sqrt2,
    \qquad
    \lambda_{\min}(W_{ab})=-1-2\sqrt2 .
\end{equation}
Let $D_{\mathrm{STAB}}(\rho)=\frac12\inf_{\sigma\in\mathrm{STAB}}
\|\rho-\sigma\|_1$ be the trace distance to the stabilizer polytope. For any
$\sigma\in\mathrm{STAB}$,
$\Tr[W_{ab}(\rho-\sigma)]\leq 2\sqrt2\,\|\rho-\sigma\|_1$ by the spectral
range, while Eq.~\eqref{eq:app-resources-stabilizer-bound} gives
$\Tr[W_{ab}(\rho-\sigma)]\geq\Tr[W_{ab}\rho]-1$. Therefore
\begin{equation}
    D_{\mathrm{STAB}}(\rho)
    \geq\frac{[\Tr[W_{ab}\rho]-1]_+}{4\sqrt2},
    \label{eq:app-resources-distance-bound}
\end{equation}
so a witness violation lower-bounds the distance from every convex stabilizer
decomposition.
 
\subsection{Initial witness response and positivity threshold}
 
At $t=0$ the stabilizer expectations are
$\langle K_a\rangle=\langle K_b\rangle=\langle K_aK_b\rangle=1$, while
$\langle T_a\rangle=\langle T_b\rangle=0$, so $\langle W_{ab}(0)\rangle=1$.
 
We evaluate the first-order response $\Tr[\rho_0\mathcal L^\star(W_{ab})]$
term by term. For a Pauli operator $P$, onsite depolarizing noise gives
\begin{equation}
    \sum_j\mathcal D_j^\star(P)
    =-\Bigl(\sum_{j\in\operatorname{supp}(P)}\gamma_j\Bigr)P .
\end{equation}
Because $K_a$ and $K_b$ have disjoint supports, the noise contributions to
$\langle K_a+K_b-K_aK_b\rangle$ cancel at first order, and the contributions to
$\langle T_a\rangle$ and $\langle T_b\rangle$ vanish since these have zero
initial expectation. The Hamiltonian $H_G$ contributes nothing, as
$\langle G|[H_G,K_i]|G\rangle=0$ for every stabilizer $K_i$, and the remaining
commutators of $H_G$ with $T_a,T_b$ produce Pauli strings outside the
stabilizer group, whose expectation vanishes. Finally, the extra coupling
gives
\begin{equation}
\begin{aligned}
    i[gZ_aZ_b,T_a]&=2gK_a,\\
    i[gZ_aZ_b,T_b]&=2gK_b,
\end{aligned}
\end{equation}
while $i[gZ_aZ_b,K_a]$ and $i[gZ_aZ_b,K_b]$ are proportional to $T_a$ and
$T_b$ and so have zero initial expectation. Altogether,
\begin{equation}
    \left.\frac{d}{dt}\Tr[W_{ab}\rho_t]\right|_{t=0}
    =\Tr[\rho_0\mathcal L^\star(W_{ab})]=4g .
\end{equation}
 
For the Ising model with transverse field $h$ the local threshold is
$\gamma_{c,i}=2(|h|+\sum_{j\in N(i)}|J_{ij}|)$. Since $a$ and $b$ are not
adjacent in the original graph, adding $gZ_aZ_b$ changes only the thresholds at
the two endpoints, each by $2|g|$:
\begin{equation}
    \gamma^{\mathrm{res}}_{c,i}
    =\gamma_{c,i}+2|g|(\delta_{ia}+\delta_{ib}).
\end{equation}
The first-order magic generation therefore persists whenever all noise rates
lie above the updated threshold.
 
\subsection{Entropy bound from the average stabilizer}
 
Fix a bipartition $V=A\sqcup B$, and let $\Omega_{AB}$ be the submatrix of the
original adjacency matrix crossing the cut, with
\begin{equation}
    r=\operatorname{rank}_{\mathbb F_2}\Omega_{AB}.
\end{equation}
The Schmidt decomposition of $|G\rangle$ across $A:B$ has $2^r$ equal
coefficients, so its entanglement entropy is $r$ bits. The same holds for every
graph-basis state $|G_s\rangle=Z^s|G\rangle$.
 
Define $q_i=(1-\Tr[K_i\rho])/2$ and
$p=n^{-1}\sum_iq_i=(1-\Tr[\overline K\rho])/2$. The graph-stabilizer twirl is
\begin{equation}
    \mathcal T_G(\rho)
    =2^{-n}\sum_{v\in\mathbb F_2^n}K^v\rho K^v,
    \qquad K^v=\prod_iK_i^{v_i}.
    \label{eq:app-resources-twirl}
\end{equation}
Each $K^v$ is a tensor product of single-qubit Paulis, so the twirl is a
mixture of local unitaries and hence an LOCC operation across $A:B$. It
preserves every $q_i$ and dephases the state in the graph basis,
\begin{equation}
    \widetilde\rho
    =\mathcal T_G(\rho)
    =\sum_{s\in\mathbb F_2^n}p_s|G_s\rangle\!\langle G_s| .
\end{equation}
The weights $p_s$ form a classical syndrome distribution
$S=(S_1,\ldots,S_n)$ with $\Pr(S_i=1)=q_i$. Subadditivity of the Shannon
entropy and concavity of $h_2$ give
\begin{equation}
    S(\widetilde\rho)=H(S)
    \leq\sum_i h_2(q_i)\leq nh_2(p).
    \label{eq:app-resources-syndrome-entropy}
\end{equation}
Concavity of the von Neumann entropy gives, on the other hand,
\begin{equation}
    S(\widetilde\rho_B)
    \geq\sum_s p_s S(\Tr_A|G_s\rangle\!\langle G_s|)
    =r .
\end{equation}
The one-way hashing inequality of Devetak and
Winter~\cite{Devetak_2005} states that the coherent
information provides an achievable asymptotic
entanglement-distillation rate,
\begin{equation}
    D_{\rightarrow}(A:B)_\rho
    \geq [S(\rho_B)-S(\rho_{AB})]_+.
\end{equation}
Since the stabilizer twirl is an LOCC operation,
one-way distillable entanglement cannot increase under
its application.
Combining these properties with the entropy bounds above
gives
\begin{align}
    D_{\rightarrow}(A:B)_\rho
    &\geq D_{\rightarrow}(A:B)_{\widetilde\rho}
    \geq [S(\widetilde\rho_B)-S(\widetilde\rho)]_+\nonumber\\
    &\geq\Bigl[r-\sum_i h_2(q_i)\Bigr]_+
    \geq[r-nh_2(p)]_+ .
    \label{eq:app-resources-hashing}
\end{align}
This proves Eq.~\eqref{eq:expander-resources-distillable}. When $r=\Omega(n)$,
any strictly positive lower bound on $D_{\rightarrow}/n$ certifies extensive
one-way distillable entanglement.
 
A linear entanglement witness follows from the same chain. For a separable
state, the twirled state $\widetilde\rho$ is also separable and so satisfies
$S(\widetilde\rho)\geq S(\widetilde\rho_B)\geq r$. Combined with
Eq.~\eqref{eq:app-resources-syndrome-entropy} this forces $h_2(p)\geq r/n$.
Choosing $p_\star\in[0,1/2]$ with $h_2(p_\star)=r/n$ and setting
$k_{\mathrm{crit}}=1-2p_\star$, every separable state therefore obeys
$\Tr[\overline K\rho]\leq k_{\mathrm{crit}}$, and
\begin{equation}
    \mathcal W_{A:B}=k_{\mathrm{crit}}\1-\overline K,
    \qquad
    \Tr[\mathcal W_{A:B}\rho]<0
    \ \Longrightarrow\ \rho\text{ is entangled across }A:B.
    \label{eq:app-resources-entanglement-witness}
\end{equation}
 
\subsection{Statistical lower bounds}
 
In the positive-rate regime, the single-trajectory estimator of $k(t)$ takes
values in $[-1,1]$, since $\|\overline K\|_{\mathcal P,1}=1$, where
$\|\cdot\|_{\mathcal P,1}$ denotes the one-norm of the Pauli coefficients. Note here we use the centered terminal readout \(2g_{\rho_0}(s,P)-1=s\operatorname{Tr}(\rho_0P)\). Sampling the initial stabilizer uniformly and starting with its positive label therefore gives a single-trajectory estimator in \([-1,1]\).
Given a confidence interval $k(t)\in[k_-(t),k_+(t)]$, we obtain
\begin{equation}
    p(t)\in[p_-(t),p_+(t)]
    :=\left[\frac{1-k_+(t)}2,\frac{1-k_-(t)}2\right]\cap[0,1],
\end{equation}
and a valid lower bound on the certified entanglement density is
\begin{equation}
    d_{\mathrm{cert}}^{\mathrm{LCB}}(t)
    =\left[\frac rn-
    \max_{p\in[p_-(t),p_+(t)]}h_2(p)\right]_+ .
    \label{eq:app-resources-confidence}
\end{equation}
The maximum equals one if the interval contains $1/2$; otherwise it is attained
at the endpoint closest to $1/2$.

\section{Heisenberg scaling in interacting open-system metrology}
\label{app:interacting-metrology}

\subsection{Probe state and parity measurement}
\label{subsec:ibm-protocol}

The sensing input consists of a phase-$\pi/2$ GHZ state on register
$A$ and the all-zero state on register $B$. Each register contains
$m\geq2$ qubits, and both count toward the total $N=2m$:
\begin{equation}
	\ket{\psi_0}
	=\frac{\ket{0^m}_A+i\ket{1^m}_A}{\sqrt2}\otimes\ket{0^m}_B,
	\qquad
	\rho_0=\ketbra{\psi_0}{\psi_0}.
	\label{eq:ibm-input}
\end{equation}
We take this stabilizer state as the input to the sensing
dynamics.\footnote{The probe can be prepared from the logical
	all-zero product state with a Clifford circuit: apply a Hadamard
	and then an $S=\operatorname{diag}(1,i)$ gate to $A_1$, followed by
	a CNOT from $A_1$ to every other qubit of $A$. Leave $B$ untouched.}

Evolve $\rho_0$ under $\mathcal L_\omega$ for time $T$. The measured
observable is $P=\prod_{j=1}^m X_{A_j}$, obtained by multiplying
the outcomes of ideal local $X$ measurements on $A$. We exclude
preparation and measurement time and errors from the precision
comparison. The parity mean is
\begin{equation}
	\mu(\omega)=\Tr\!\left[\rho_0 e^{T\mathcal L_\omega^\star}(P)\right].
	\label{eq:ibm-mean}
\end{equation}
This single Pauli observable and the efficiently computable initial-state
expectations place the calculation in the Heisenberg-picture framework
of Sec.~\ref{sec:general-framework}, with the simulation algorithm and
cost bounds given in Sec.~\ref{subsec:general-cost}.

\subsection{Interacting Hamiltonian and local noise}
\label{subsec:ibm-model}

Choose a connected simple undirected graph $G_B=(V_B,E_B)$ on register
$B$, with $V_B=\{1,\ldots,m\}$. The numerical choices of $E_B$ are
specified in Sec.~\ref{subsec:ibm-numerics}. We take
\begin{align}
	H_0&=g\sum_{j=1}^m X_{A_j}Z_{B_j}
	+\sum_{\{j,k\}\in E_B}J_{jk}X_{B_j}X_{B_k}
	+\sum_{j=1}^m h_j Z_{B_j},
	\label{eq:ibm-hamiltonian}\\
	H_\omega&=H_0+\omega S_z,\qquad
	S_z=\frac12\sum_{j=1}^m(Z_{A_j}+Z_{B_j}),\qquad g>0.
	\label{eq:ibm-signal}
\end{align}
The terms acting within $B$ form a transverse-field Ising model:
A local basis change, via Hadamard transformations on all $B$ qubits,
puts them in the $ZZ$-interaction, $X$-field form of
Eq.~\eqref{eq:expander-H}, here with site-dependent fields and
additional couplings to register $A$.
Here $\omega$ is the residual unknown frequency about the reference
value $\omega=0$. The unknown-frequency term $\omega S_z$ acts on both registers
throughout the interrogation, concurrently with $H_0$ and the noise.
The sensing Lindbladian is
\begin{align}
	\mathcal L_\omega(\rho)
	={}&-i[H_\omega,\rho]
	+\frac{\Gamma}{2}\sum_{j=1}^m(X_{A_j}\rho X_{A_j}-\rho)
	+\frac{\lambda}{2}\sum_{j=1}^m(Z_{A_j}\rho Z_{A_j}-\rho)
	\nonumber\\
	&+\frac12\sum_{j=1}^m\left[
	r_j^X(X_{B_j}\rho X_{B_j}-\rho)
	+r_j^Z(Z_{B_j}\rho Z_{B_j}-\rho)\right].
	\label{eq:ibm-generator}
\end{align}
All rates are nonnegative. The normalization is such that a term
$\frac r2(X\rho X-\rho)$ damps $Y$ and $Z$ at rate $r$.

Write $s_j=\sum_{\substack{k=1\\\{j,k\}\in E_B}}^m|J_{jk}|$.
For $\omega$ in the interval $|\omega|\leq w$,\footnote{Computing
$\Delta\omega_{\rm loc}$ in Eq.~\eqref{eq:interacting-metrology-sensitivity}
using the derivative estimator below requires stochastic evolution only
at $\omega=0$ [Eq.~\eqref{eq:ibm-duhamel}]. For this computation, one
may restrict the positivity requirement to $w=0$ while retaining the
same noise rates. We state the conditions for a nonzero interval for
generality.} a convenient choice is
\begin{equation}
	\lambda=\frac{c}{mT}+\delta,\qquad
	w=\frac{c}{mT},\qquad
	\Gamma=2g,\qquad
	r_j^X=2s_j,\qquad
	r_j^Z\geq2(|h_j|+g)+w,
	\quad c>0,\ \delta\geq0.
	\label{eq:ibm-noise-choice}
\end{equation}
The numerical experiments keep $g,\Gamma,T$, the graph degree,
the couplings, and the $B$ noise rates bounded independently of $N$.

\subsection{Exact local positivity conditions}
\label{subsec:ibm-positivity}

Apply Theorem~\ref{thm:exact-local-threshold}, with its local margins
\eqref{eq:local-single-site-margin} and inequalities
\eqref{eq:general-single-site-condition}. At an $A$ site the
$X,Y,Z$ conditions are, respectively,
\begin{equation}
	\lambda-|\omega|\geq0,\qquad
	\Gamma+\lambda-|\omega|\geq2g,\qquad
	\Gamma\geq2g.
	\label{eq:ibm-positive-a}
\end{equation}
The $B$ noise damps $X,Y,Z$ at rates
$r_j^Z,r_j^X+r_j^Z,r_j^X$, respectively.
The one-site Hamiltonian is $(h_j+\omega/2)Z_{B_j}$.
Consequently, the three exact conditions at a fixed $\omega$ are
\begin{align}
	r_j^Z-|2h_j+\omega|&\geq2g,
	\nonumber\\
	r_j^X+r_j^Z-|2h_j+\omega|&\geq2(g+s_j),
	\nonumber\\
	r_j^X&\geq2s_j .
	\label{eq:ibm-positive-b}
\end{align}
Uniformly for $\omega\in[-w,w]$, replace $|2h_j+\omega|$ by
$2|h_j|+w$. The choice \eqref{eq:ibm-noise-choice} satisfies
all $3N$ inequalities.

\subsection{Local sensitivity and a size-uniform lower bound}
\label{subsec:ibm-sensitivity}

The observable $P=\prod_{j=1}^m X_{A_j}$ has a simple evolution equation
at the reference value $\omega=0$:
\begin{equation}
	\mathcal L_0^\star(P)=-m\lambda P,\qquad \mu(0)=0.
	\label{eq:ibm-zero}
\end{equation}
To calculate the frequency derivative, define
\begin{equation}
 Q_j=Y_{A_j}\prod_{\substack{k=1\\k\neq j}}^m X_{A_k}.
 \label{eq:ibm-response-operators}
\end{equation}
Then $\partial_\omega\mathcal L_\omega^\star(P)|_0
=i[S_z,P]=-\sum_{j=1}^mQ_j$.
Duhamel's formula gives
\begin{equation}
	\mu'(0)=
	-\sum_{j=1}^m\int_0^T e^{-m\lambda(T-u)}
	\Tr\!\left[\rho_0e^{u\mathcal L_0^\star}(Q_j)\right]\,du.
	\label{eq:ibm-duhamel}
\end{equation}
The signal on $B$, $\frac{\omega}{2}\sum_{j=1}^m Z_{B_j}$,
commutes with $P$ and therefore contributes no term
to Eq.~\eqref{eq:ibm-duhamel}, although $B$ participates in the subsequent
interacting correlation functions.

At $\omega=0$, where $\mu(0)=0$,
Eq.~\eqref{eq:interacting-metrology-sensitivity} gives
\begin{equation}
	\Delta\omega_{\rm loc}=
	\frac{1}{|\mu'(0)|\sqrt{N_{\rm exp}}}.
	\label{eq:ibm-local-uncertainty}
\end{equation}
We now bound the response without solving
\eqref{eq:ibm-duhamel}. Define
\begin{equation}
 D_j=Z_{A_j}Z_{B_j}\prod_{\substack{k=1\\k\neq j}}^m X_{A_k},
 \qquad i[gX_{A_j}Z_{B_j},Q_j]=-2gD_j.
 \label{eq:ibm-response-commutator}
\end{equation}
All other terms of $H_0$ commute with $Q_j$.
Remove the $A$-register $X$ noise from
$\mathcal L_0$ to obtain another physical unital generator
$\mathcal K$, defined explicitly by
$\mathcal K(\rho)=\mathcal L_0(\rho)-\frac{\Gamma}{2}\sum_{k=1}^m
(X_{A_k}\rho X_{A_k}-\rho)$.
The operator $Q_j$ is odd under conjugation by
$X_{A_j}$ and even under conjugation by every other $X_{A_k}$.
Since $H_0$ commutes with every $X_{A_k}$, the Hamiltonian preserves
this sector, as does the remaining Pauli noise.
The removed noise therefore acts as the scalar $-\Gamma$ on the
entire evolving sector, giving
\begin{equation}
	e^{u\mathcal L_0^\star}(Q_j)
	=e^{-\Gamma u}e^{u\mathcal K^\star}(Q_j),\qquad
	\mathcal K^\star(Q_j)=-m\lambda Q_j-2gD_j .
	\label{eq:ibm-sector}
\end{equation}
Unital complete positivity makes $e^{u\mathcal K^\star}$
contractive in operator norm. For $0\leq u\leq T$, write
$f_j(u)=\Tr[\rho_0e^{u\mathcal K^\star}(Q_j)]$; the initial probe
gives $f_j(0)=\Tr[\rho_0Q_j]=1$. Integrating its derivative yields
\[
 f_j(u)=1+\int_0^u
 \Tr\!\left[\rho_0e^{s\mathcal K^\star}
 \bigl(\mathcal K^\star(Q_j)\bigr)\right]ds.
\]
For Hermitian $A$, $\Tr[\rho_0A]\geq-\|A\|$. Thus contractivity,
Eq.~\eqref{eq:ibm-sector}, and $\|Q_j\|=\|D_j\|=1$ give
\begin{align*}
 \Tr\!\left[\rho_0e^{s\mathcal K^\star}
 \bigl(\mathcal K^\star(Q_j)\bigr)\right]
 &\geq-\left\|e^{s\mathcal K^\star}
 \bigl(\mathcal K^\star(Q_j)\bigr)\right\|\\
 &\geq-\|\mathcal K^\star(Q_j)\|
 =-\|-m\lambda Q_j-2gD_j\|\geq-(m\lambda+2g).
\end{align*}
Substituting this bound into the integral gives
\begin{equation}
	\Tr\!\left[\rho_0e^{u\mathcal K^\star}(Q_j)\right]
	\geq 1-u(2g+m\lambda).
	\label{eq:ibm-contraction}
\end{equation}
At the baseline $\delta=0$, hence $m\lambda=c/T$, substitution
into \eqref{eq:ibm-duhamel} yields
\begin{equation}
	-\frac{\mu'(0)}{mT}\geq
	b:=\frac{e^{-c}}{T}\int_0^T
	e^{-(\Gamma-c/T)u}\left[1-(2g+c/T)u\right]du .
	\label{eq:ibm-bound}
\end{equation}
Whenever $b>0$, this proves an extensive signal slope $\mu'(0)$ independently
of the size and details of the connected register. For the fixed
parameters used below,
\begin{equation}
	T=0.5,\quad g=2,\quad \Gamma=4,\quad c=0.2,
	\qquad b\simeq0.08103998>0.
	\label{eq:ibm-parameters}
\end{equation}
For the upper bound on $-\mu'(0)/(mT)$, each expectation in \eqref{eq:ibm-duhamel}
has magnitude at most one, by operator-norm contractivity. Thus
$|\mu'(0)|\leq mT$. Together with \eqref{eq:ibm-bound} this gives
\begin{equation}
	\frac{2}{NT\sqrt{N_{\rm exp}}}
	\leq \Delta\omega_{\rm loc}\leq
	\frac{2}{NTb\sqrt{N_{\rm exp}}}.
	\label{eq:ibm-heisenberg}
\end{equation}
This proves local Heisenberg scaling at fixed $T$.
The actual slope within these bounds is computed from the
interacting dynamics.

\subsection{Stochastic estimation and efficiency}
\label{subsec:ibm-estimator}

Equation~\eqref{eq:ibm-duhamel} allows us to calculate $\mu'(0)$ using
our parity-frame Monte Carlo algorithm at $\omega=0$. We sample a site
$J$ uniformly from $\{1,\ldots,m\}$ and a time $U$ uniformly from
$[0,T]$, and evolve the signed Pauli label $(+1,Q_J)$ for time $U$.
If its final label is $(S_U,P_U)$, then
\begin{equation}
 Z=e^{-m\lambda(T-U)}S_U\Tr[\rho_0P_U],\qquad
 \mathbb E Z=-\frac{\mu'(0)}{mT},\qquad |Z|\leq1.
 \label{eq:ibm-direct-estimator}
\end{equation}
The initial stabilizer state permits efficient evaluation of the final
Pauli expectation (Appendix~\ref{app:stabilizer-terminal}). In the
implementation, averaging over sign flips reduces the sampling variance
without changing the mean.

For bounded local parameters and graph degree, trajectory generation has
polynomial cost. Together with $|Z|\leq1$,
Proposition~\ref{prop:general-complexity} therefore gives polynomial
runtime for estimating the normalized slope to fixed additive accuracy.
At baseline noise, its positive, size-independent lower bound in
Eq.~\eqref{eq:ibm-bound} also guarantees polynomial cost for fixed
relative accuracy.

\subsection{Numerical setup and results}
\label{subsec:ibm-numerics}

\begin{table}[t]
	\centering
	\caption{Squared uncertainty ratio,
		computed from the stochastic slope estimate described in
		Sec.~\ref{subsec:ibm-estimator}.
		Values above one indicate precision better than the SQL.
		All $N=2m$ physical spins are counted.
		Intervals are approximate 95\% Monte Carlo intervals.
		At fixed $N=4000$, increasing $m\delta T$ reduces the ratio
		through the SQL value of one, while the positive-mapping conditions remain satisfied.}
	\label{tab:ibm-results}
	\begin{tabular}{rrrr}
		\hline
		$N$ & $m\delta T$ & $(\Delta\omega_{\rm SQL}/\Delta\omega_{\rm loc})^2$ & 95\% interval\\
		\hline
		4 & 0.0 & 0.0839 & [0.0825, 0.0853]\\
		6 & 0.0 & 0.1437 & [0.1416, 0.1457]\\
		16 & 0.0 & 0.4087 & [0.4033, 0.4140]\\
		32 & 0.0 & 0.8237 & [0.8130, 0.8345]\\
		64 & 0.0 & 1.6634 & [1.6419, 1.6850]\\
		256 & 0.0 & 6.5648 & [6.4793, 6.6508]\\
		1024 & 0.0 & 26.4590 & [26.1159, 26.8042]\\
		4000 & 0.0 & 103.6074 & [102.2636, 104.9599]\\
		10000 & 0.0 & 258.4170 & [255.0643, 261.7915]\\
		4000 & 2.2 & 1.2720 & [1.2555, 1.2886]\\
		4000 & 2.4 & 0.8526 & [0.8416, 0.8638]\\
		4000 & 4.0 & 0.0348 & [0.0343, 0.0352]\\
		\hline
	\end{tabular}
\end{table}

We use the parameters in Eq.~\eqref{eq:ibm-parameters}, with
\begin{equation}
 r_j^X=2s_j,\qquad r_j^Z=4.9.
 \label{eq:ibm-numerical-settings}
\end{equation}
For each simulated even $m\geq4$, register $B$ has a connected,
simple 3-regular interaction graph. For $m=2,3$, we use a single edge
and a triangle, respectively. The couplings $J_{jk}$ have independently
chosen uniform signs and magnitudes uniform on $[2,4]$, and $h_j$ is
uniform on $[0.15,0.20]$. These settings satisfy the positivity
conditions in Eqs.~\eqref{eq:ibm-positive-a}--\eqref{eq:ibm-positive-b}.

For $N\in\{4,6,16,32,64,256,1024,4000,10000\}$, we use
$2\times10^5$ independent trajectory samples per size and scan the
added dephasing over
\begin{equation}
 m\delta T\in\{0,0.2,0.4,\ldots,5\}.
 \label{eq:ibm-noise-grid}
\end{equation}
Figure~\ref{fig:ibm-gains} and Table~\ref{tab:ibm-results} report
\[
 \left(\frac{\Delta\omega_{\rm SQL}}{\Delta\omega_{\rm loc}}\right)^2
 =\frac{\mu'(0)^2}{NT^2},
\]
with $\mu'(0)$ computed by stochastic simulation. Values above one
indicate precision better than the SQL; the reported intervals quantify
Monte Carlo sampling uncertainty.

At baseline noise, enhancement appears already at $N=64$ and extends
to $N=10000$. Increasing the dephasing reduces the advantage and
eventually moves this measurement below the SQL, while preserving
the positive stochastic mapping.

\end{document}